\documentclass[11pt,a4paper]{article}
\usepackage[T1]{fontenc}
\usepackage{lmodern}
\usepackage[textwidth=6.5in,vmargin=28.5mm,hcentering]{geometry}
\usepackage{amsmath,amssymb,amsthm}
\usepackage{microtype}
\usepackage{booktabs,needspace}
\usepackage{algorithm,algpseudocode}
\usepackage{xcolor}
\definecolor{linkblue}{RGB}{26,64,108}
\usepackage[colorlinks,linkcolor=linkblue,citecolor=black,urlcolor=linkblue]{hyperref}

\newtheorem{theorem}{Theorem}
\newtheorem{proposition}{Proposition}
\newtheorem{lemma}[proposition]{Lemma}
\newtheorem*{communication}{Corollary}
\newcounter{proofstep}[subsection]
\newcommand{\proofstep}[1]{%
  \par\Needspace{4\baselineskip}\smallskip\noindent\refstepcounter{proofstep}%
  \textbf{Step~\theproofstep.} \textit{#1.}\enspace\ignorespaces}
\newcommand{\technique}[1]{\textbf{#1}}
\newtheorem*{informalalgorithm}{\hyperref[thm:algorithm]{Theorem~\ref*{thm:algorithm}}}
\newcommand{\E}{\mathbb{E}}
\newcommand{\Rev}{\operatorname{Rev}}
\newcommand{\Var}{\operatorname{Var}}
\newcommand{\ind}{\mathbf{1}}
\newcommand{\norm}[1]{\lVert #1\rVert_1}
\newcommand{\ceil}[1]{\left\lceil #1\right\rceil}
\newtheorem*{maintheorem}{\hyperref[thm:sharp]{Theorem~\ref*{thm:sharp}}}
\hypersetup{pdfkeywords={Multi-item auctions, menu complexity, revenue maximization, EPTAS},pdfauthor={Tingyi Lin, Yichen Shi, Hongrui Xie},pdftitle={Computing Near-Optimal Auctions with Linear-Size Menus}}

\begin{document}

\title{\vspace*{72pt}Computing Near-Optimal Auctions with Linear-Size Menus}
\author{%
  \Large Tingyi Lin\thanks{Tropic Research Institute and UIUC.
    \texttt{tingyi3 [at] illinois [dot] edu}}
  \and
  \Large Yichen Shi\thanks{Zhongnan University of Economics and Law.
    \texttt{shiyichen [at] stu [dot] zuel [dot] edu [dot] cn}}
  \and
  \Large Hongrui Xie\thanks{Marshall School of Business, University of Southern California.
    \texttt{hongruix [at] usc [dot] edu}}}
\date{}
\maketitle

\vspace{26pt}
\begin{abstract}
How many options does a seller need to earn nearly optimal revenue
from one additive buyer, and how long does it take to find them?
We show that a linear number of options suffices for every fixed
relative loss. Given a finite list of rational values and probabilities
for each item, we can find the menu in polynomial time for any fixed
loss. The degree of the polynomial is independent of the loss.

The buyer values a set at the sum of its item values. Each option
specifies a price and a delivery probability for each item. The
\(m\) item values are independent and may have different distributions
with unbounded support. We assume positive finite optimal revenue.
At fixed relative loss \(0<\varepsilon<1\), the worst-case minimum
menu size is \((1-\varepsilon+o(1))m\). This improves the exponential
upper bound of Babaioff, Gonczarowski, and Nisan~\cite{bgn17} and
answers both parts of their Open Problem~1.6.
\par\medskip
\noindent\textbf{Keywords:} Multi-item auctions, menu complexity, revenue maximization, EPTAS\par
\noindent\textbf{JEL codes:} D44, D82, C63
\end{abstract}

\section{Introduction}\label{sec:introduction}

A seller who posts a price for each of \(m\) items writes down \(m\)
numbers. A buyer who can buy any subset has \(2^m\) choices.
How many choices does the seller need to earn \(99\%\) of the
optimal expected revenue? Can the seller find them in polynomial time?

One buyer values a set at the sum of its item values. The seller
knows the distributions of the independent nonnegative values,
which may differ and have unbounded support. Only the buyer
observes the values. An option specifies a price and a delivery
probability for each item. A \emph{deterministic single-item offer}
delivers one item with certainty and no other item.
The buyer chooses one option to maximize expected value less price,
breaking ties in favor of the higher price.
We count the \emph{outside option}, in which the buyer receives
no items and pays nothing.
We assume positive finite optimal revenue.

Let \(\varepsilon\) be the fraction of optimal revenue the seller
can afford to lose. Babaioff, Gonczarowski, and
Nisan~\cite[Theorem~1.1 and Open Problem~1.6]{bgn17} give an
exponential bound of \(((\log m)/\varepsilon)^{O(m)}\) options.
They ask whether polynomial or at least quasipolynomial size
suffices for every fixed loss.

Computing the exact optimal revenue is \(\#\mathrm{P}\)-hard even
for identically distributed values when the support size is part
of the input~\cite[Theorem~B]{llw26}. Kothari et al.\
\cite[Open Question~1]{kms19} ask whether a near-optimal auction
for an additive buyer can be found in subexponential time in \(m\).

\subsection{Our Results}\label{sec:results}

\begingroup
\setlength{\fboxrule}{.55pt}
\setlength{\fboxsep}{8pt}
\noindent\fbox{%
\begin{minipage}{\dimexpr\linewidth-2\fboxsep-2\fboxrule\relax}
\begin{maintheorem}[Main Theorem, informal]
For any fixed loss \(0<\varepsilon<1\), at most \(m+C_\varepsilon\)
options suffice. We need at most one deterministic single-item offer per item
and at most \(C_\varepsilon\) other options, including the outside option.
This constant depends only on the loss. In the worst case the
minimum number of options per item tends to \(1-\varepsilon\).
\end{maintheorem}
\begin{informalalgorithm}[Algorithm, informal]
Given a finite list of rational values and probabilities for each
item and a rational loss \(\varepsilon\), we compute a menu as in
Theorem~\ref{thm:sharp} in polynomial time for fixed \(\varepsilon\).
The degree is independent of the loss. The input length counts all
the bits in the lists and in \(\varepsilon\).
\end{informalalgorithm}
\end{minipage}}\par
\endgroup\vspace{4pt}

\smallskip
\noindent See \hyperref[thm:sharp]{Theorem~\ref*{thm:sharp} in Section~\ref*{sec:main}}
and \hyperref[thm:algorithm]{Theorem~\ref*{thm:algorithm} in Section~\ref*{sec:algorithm}}
for the formal statements. At a target of \(99\%\), the worst case
calls for about \(99\) options per \(100\) items as \(m\) grows.

\subsection{Why the Results Matter}\label{sec:meaning}

With two values per item, the seller reads \(2m\) entries but faces
\(2^m\) possible value vectors. Theorem~\ref{thm:algorithm} gives
an efficient polynomial-time approximation scheme that reads
the individual lists and writes down the entire menu. When the
total input length is polynomial in \(m\), this answers the
running-time question of Kothari et al.~\cite[Section~1.7]{kms19}
for explicit inputs.

How many bits must the buyer and seller exchange to agree on the
outcome? At separate prices, distinguishing \(2^m\) subsets takes
\(m\) bits. Babaioff et al.~\cite[p.~4]{bgn17} ask whether logarithmic
or polylogarithmic communication suffices for near-optimal revenue.
With a public menu the \hyperref[cor:bits]{corollary to Theorem~\ref*{thm:sharp}}
gives an exact deterministic cost, the base-two logarithm of the
worst-case minimum menu size rounded up. For fixed \(\varepsilon\)
this is \(\log_2 m+O_\varepsilon(1)\) bits. Once \(m\) is large enough,
\(\ceil{\log_2 m}\) bits suffice.

The price of higher accuracy can be steep. Even for binary values,
any uniform bound \(m+C_\varepsilon\) needs \(C_\varepsilon\) at
least exponential in \(1/\varepsilon\). Our construction gives a tower of exponentials
(Section~\ref{sec:discussion}).

\subsection{Compressing a Menu}\label{sec:tool}

If each item is worth a dollar for sure, single-item offers alone
earn at most a dollar because the buyer cannot combine them. Selling
all \(m\) items together earns \(m\) dollars. In Theorem~\ref{thm:sharp}
the other options share a partition into at most \(C_\varepsilon\)
groups. Each gives items in the same group equal delivery
probabilities (Figure~\ref{fig:menu}).

Both theorems use \technique{menu compression}
(Proposition~\ref{prop:bounded} in Section~\ref{sec:plan}).
Given upper bounds on each independent value, their expected
sum, and the prices, we can compress any finite menu to a constant number
of groups and options at any fixed loss in dollars. We preserve
the price bound and each item's upper limit on delivery probability.
If an item is offered with probability at most \(90\%\), for instance,
the seller still has at least ten percentage points to sell.

\subsection{Why the Results Are Unexpected}\label{sec:unexpected}

Does a polynomial number of options suffice for every fixed loss?
Babaioff et al.~\cite[p.~4, footnote~5]{bgn17} write,
\textquotedblleft The authors have opposing conjectures regarding the
answer to this open problem.\textquotedblright{}
Their upper bound is exponential in \(m\). At a loss of \(1/m\),
exponentially many options are necessary even to approximate the
revenue from separate sales~\cite[Theorem~1.5]{bgn17}. One might
therefore expect rapid growth even at a loss of one percent.
Yet at any fixed loss a constant number of options covers all
purchases of several items at once.

Why should a short menu be easy to find? Even two groups allow
\(2^{m-1}-1\) partitions into nonempty groups. Yet for fixed loss we
need only a constant number of linear programs, each with a constant
number of variables and constraints. The distributions can all differ.

\subsection{Ideas of the Proofs}\label{sec:ideaexample}

Two items are worth three cents and one cent. Giving just the first
item is worth three cents. Giving each with probability one half is
worth only two. We match three cents by giving each with probability
three quarters. But if the second item gains a dollar, the new option
gains \(75\) cents while the original gains nothing. The buyer may
now turn down a more expensive offer.

Call the initial amounts the \emph{low values} and the extra dollar
the \emph{extra value}. We put the dollar on the first item with
probability three quarters, its share of the total low value,
and on the second otherwise.
Both options gain \(75\) cents on average (Table~\ref{tab:values}).
Since the buyer sees where the dollar lands, we use the same draw
for all options and compare choices before averaging.
Section~\ref{sec:ideas} shows how to form groups so this change
barely affects the distribution of values.

To search for the groups, we compare partial assignments by the
distribution of each group's total value and the revenue still
available from individual sales. We keep one assignment for each
small range of these quantities (Section~\ref{sec:algorithm}).

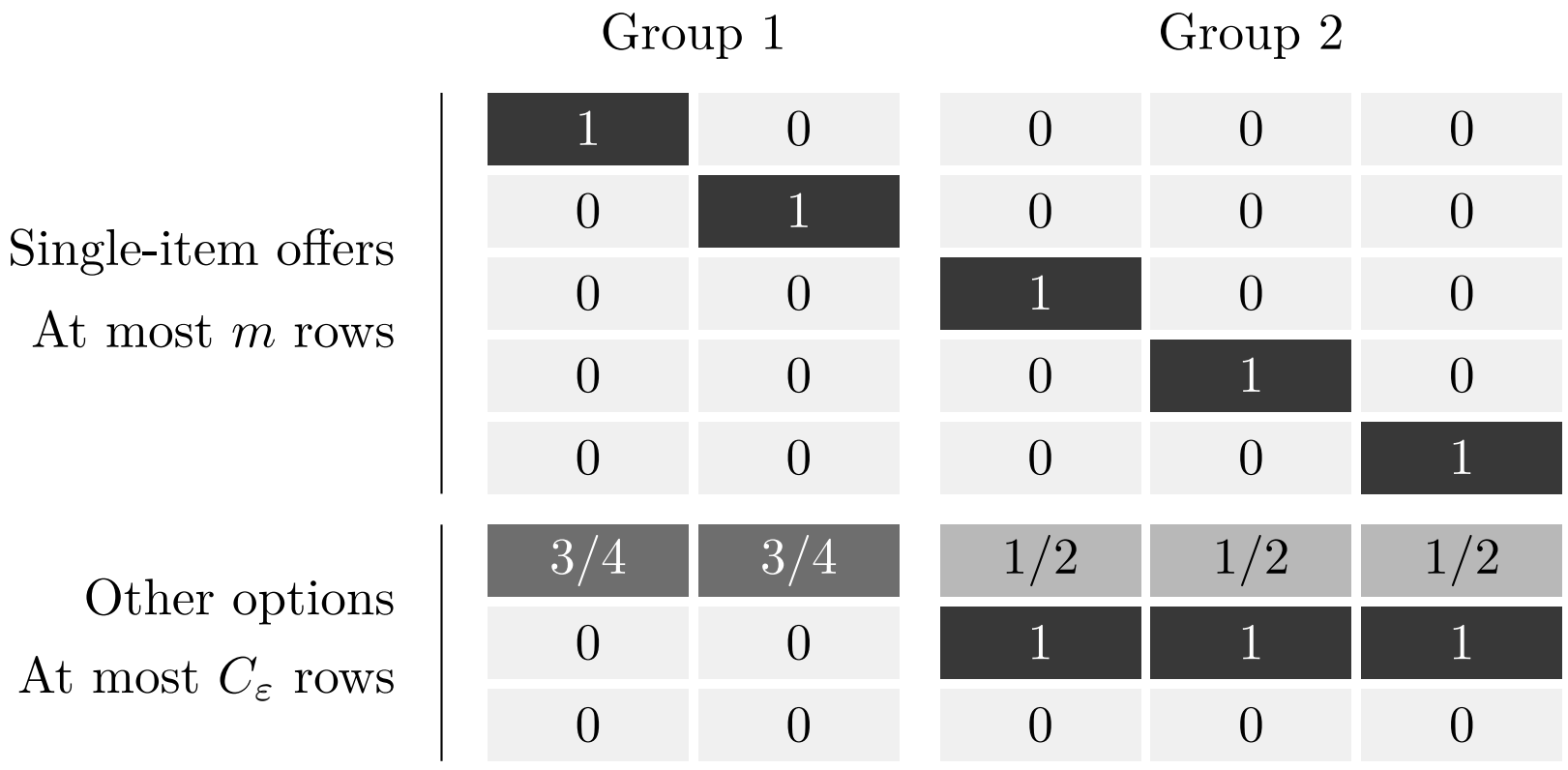
\begin{figure}[htbp]
\centering
\small
\setlength{\unitlength}{1pt}
\newcommand{\menucell}[3]{%
  \put(#1,0){\color[gray]{#2}\rule{39pt}{14pt}}%
  \put(#1,0){\makebox(39,14){\ifdim#2pt<.55pt\color{white}\fi #3}}}
\newcommand{\mpzero}[1]{\menucell{#1}{.94}{0}}
\newcommand{\mpone}[1]{\menucell{#1}{.22}{1}}
\newcommand{\menuline}[5]{%
  #1{0}#2{41}#3{88}#4{129}#5{170}}
\newcommand{\mpthree}[1]{\menucell{#1}{.43}{\(3/4\)}}
\newcommand{\mphalf}[1]{\menucell{#1}{.72}{\(1/2\)}}
\begin{picture}(334,151)
  \put(125,134){\makebox(80,14){Group 1}}
  \put(213,134){\makebox(121,14){Group 2}}
  \put(125,116){\menuline\mpone\mpzero\mpzero\mpzero\mpzero}
  \put(125,100){\menuline\mpzero\mpone\mpzero\mpzero\mpzero}
  \put(125,84){\menuline\mpzero\mpzero\mpone\mpzero\mpzero}
  \put(125,68){\menuline\mpzero\mpzero\mpzero\mpone\mpzero}
  \put(125,52){\menuline\mpzero\mpzero\mpzero\mpzero\mpone}
  \put(125,32){\menuline\mpthree\mpthree\mphalf\mphalf\mphalf}
  \put(125,16){\menuline\mpzero\mpzero\mpone\mpone\mpone}
  \put(125,0){\menuline\mpzero\mpzero\mpzero\mpzero\mpzero}
  \put(0,92){\makebox(107,14)[r]{Single-item offers}}
  \put(0,77){\makebox(107,14)[r]{At most \(m\) rows}}
  \put(0,24){\makebox(107,14)[r]{Other options}}
  \put(0,9){\makebox(107,14)[r]{At most \(C_\varepsilon\) rows}}
  \put(116,52){\line(0,1){78}}
  \put(116,0){\line(0,1){46}}
\end{picture}
\caption{The buyer chooses one row. The five columns give the delivery
probabilities of five items. The last row is the outside option. Prices
are omitted.}\label{fig:menu}
\end{figure}

\begin{table}[htbp]
\centering
\caption{Values in cents before payment. The last column averages the
two locations of the extra dollar with probabilities \(3/4\) and \(1/4\).
The bold entries show which values agree.}\label{tab:values}
\medskip
\small
\renewcommand{\arraystretch}{1.1}
\begin{tabular*}{.96\linewidth}{@{\extracolsep{\fill}}lcccc@{}}
\toprule
& No extra & \multicolumn{2}{c}{Extra dollar on} & Mean with \\
\cmidrule(lr){3-4}
Option & dollar & First item & Second item & extra dollar \\
\midrule
First item only & \textbf{3} & 103 & 3 & \textbf{78} \\
Each with probability \(1/2\) & 2 & 52 & 52 & 52 \\
Each with probability \(3/4\) & \textbf{3} & 78 & 78 & \textbf{78} \\
\bottomrule
\end{tabular*}
\end{table}

\subsection{Limits of Existing Arguments and Related Literature}\label{sec:limits}

How much can the seller earn by selling the items separately or by
offering them all together? The better of these two methods earns
at least one sixth of optimal revenue~\cite[Theorem~2]{bilw14}.
A polynomial menu can approximate separate sales to any fixed accuracy
\cite[Theorem~1.3]{bgn17}. Together these results give a polynomial
menu for some fixed fraction of the optimum~\cite[Corollary~1.4]{bgn17}.
They leave open targets such as \(99\%\). On some instances even the
better of the two methods earns less than half the
optimum~\cite[Theorem~1.3]{hua26}.

The number of items and the allowed loss play different roles.
For two independent values with density \(2(1-t)\) at \(t\in[0,1]\),
exact optimality requires a continuum of options~\cite[Example~3]{ddt17}.
On this same distribution a relative loss of \(\varepsilon\) requires
\(\Omega(\varepsilon^{-1/4})\) options~\cite[Corollary~8]{gon18}.
We fix the loss and let the number of items grow.

\paragraph{Counting options.}
Selling separately illustrates why the measure matters. Finding a
preferred subset at posted item prices takes just one operation in the
model of Babaioff, Dobzinski, and Kupfer~\cite[pp.~3--4]{bdk23}.
Reporting the subset can take \(m\) bits. We study deterministic
communication of the price and delivery probabilities. Rubinstein
and Zhao~\cite[Theorem~3.1]{rz21} allow randomized protocols. For
bounded additive values, even with correlation, they implement the
expected payments and allocations of any truthful mechanism with
\(O(m\log m)\) bits of communication in expectation.

Kothari et al.~\cite[Definition~2.4]{kms19} count options up to
permutations of the items. Under their \emph{weak symmetric menu
complexity}, each representative can use its own group of permutations.
For even \(m\), all sets of \(m/2\) items at a common price take one
representative. We count \(\binom{m}{m/2}\) options.
Kothari et al.~\cite[Section~1.7]{kms19} call Open Problem~1.6
\textquotedblleft an important open question.\textquotedblright{}
Babaioff et al.~\cite[p.~5]{bgn17} note that the quasipolynomial
bound remained open for additive buyers
\textquotedblleft even in their more permissive symmetric menu size
model.\textquotedblright{}
Theorem~\ref{thm:sharp} also answers the symmetric menu question
in~\cite[Open Question~1]{kms19} since each option can represent
itself under the identity permutation.

\paragraph{Computing a menu.}
For one buyer with independent, identically distributed values,
Daskalakis and Weinberg~\cite[Remark~1 and Corollary~1]{dw12}
give an exact polynomial-time algorithm for a constant number of
possible values and a polynomial-time approximation scheme for
distributions with a nondecreasing hazard rate. For a density,
this rate is the density divided by the probability of exceeding
the given value. Kothari
et al.~\cite[Theorems~4.4--4.6]{kms19} give quasipolynomial bounds
on time and symmetric menu size for unit-demand buyers, who value a
set at its most valuable item. For additive buyers their schemes
cover identically distributed values or a constant number of possible
values per item. Our algorithm allows the distributions to differ
and the support sizes to grow. We use explicit rational lists.
Section~2.5 of~\cite{kms19} also allows access through sampling
and queries about the best revenue above a price threshold.

The benchmark matters even with the same input. Rubinstein
\cite[Theorem~2 and Section~6]{rub16} gives a polynomial-time
approximation scheme for the best partition of the items into
separately priced bundles. His algorithm bounds the number of
bundles containing several items and groups similar items before
searching over partitions. In a partition mechanism the buyer can
combine purchases. Our groups instead determine delivery
probabilities in a single chosen option. The comparison in
Theorem~\ref{thm:algorithm} is with the best revenue over all menus,
including lotteries.

\paragraph{Input length and precision.}
Two values per item give \(2m\) entries in the lists and \(2^m\)
possible types. Each entry can itself take many bits to write.
For bounded values and access to welfare maximization, the additive
approximation scheme of Cai, Daskalakis, and
Weinberg~\cite[Theorem~6]{cdw12} allows a small incentive error and
runs in time polynomial in the number of types of each buyer.
For one buyer with bounded independent values, Gonczarowski and
Weinberg~\cite[Theorem~5]{gw18} show that polynomially many samples
suffice for a given additive loss with exact incentive compatibility.
Their sample bound leaves the cost of optimizing on the learned
distribution open. Theorem~\ref{thm:algorithm} measures time in the
combined bit length of the marginal lists and the precision parameters.

For identically distributed two-point values, Chen et al.\
\cite[Theorems~1.1--1.2]{cmpy18} compute an optimal auction by
offering item prices and a discount on the grand bundle. When the
two-point distributions differ, finding even the best deterministic
mechanism is \(\#\mathrm{P}\)-hard. For the unrestricted optimum,
Daskalakis, Deckelbaum, and Tzamos~\cite[Theorem~1]{ddt14} show
that deciding whether a specified type receives a specified item
is \(\#\mathrm{P}\)-hard even when all optimal mechanisms agree on
probability zero or one. Liu, Liu, and Wang~\cite[Theorem~B]{llw26}
establish hardness of exact revenue and mechanism design for identical
distributions with growing support.

\paragraph{Rare sales.}
Why keep options that sell with vanishing probability? A related
question arises in fixed-price bilateral trade. There the efficient
allocation gives the good to whoever values it more, the buyer or the
seller. Lin et al.~\cite[Lemma~9.2]{lsd26} study how much of this
expected welfare a single price can guarantee. In their example a rare
buyer value contributes a fixed amount to the expected excess over one
even as its probability tends to zero. In the example of Hart and
Nisan~\cite[Example~27]{hn17} used for our lower bound, each item
likewise sells rarely but earns one in expectation when sold separately.
For fixed \(m\), as the ratios between successive prices grow, the most
any one option can earn tends to one.

Where can we save options? Babaioff et al.~\cite[Section~2.5]{bgn17}
reduce the expensive part of the menu to at most two options per item.
They round the low-priced options on a grid with one coordinate per
item. Their first grid gives a bound of \((m/\varepsilon)^{O(m)}\)
\cite[Sections~2.6--2.7]{bgn17}. A finer analysis gives
\(((\log m)/\varepsilon)^{O(m)}\)~\cite[Section~2.8 and Lemma~C.1]{bgn17}.

The two parts interact. Raising an item's delivery probability in a
low-priced option can draw buyers away from an expensive offer.
Kothari et al.~\cite[Definitions~3.3--3.4 and Theorem~8.30]{kms19}
discount prices at or below a cutoff without changing the allocations.
They split each option above the cutoff into up to \(m\) single-item
lotteries and then add one deterministic offer per item.
Proposition~\ref{prop:bounded} lets us compress the low-priced options
to a constant number while respecting a separate probability limit for
each item. We can then add the deterministic offers directly.

\section{Model}\label{sec:model}

A seller has one copy of each of \(m\) items. The seller knows the joint
distribution of the buyer's values and posts a menu before observing
them. The buyer sees the values and chooses the option that maximizes
expected value less price. The seller collects the price and draws the
set of items to deliver.

Write \(V=(V_1,\ldots,V_m)\) for the values and \(v\) for a realization.
The \(V_i\) are independent, nonnegative, and finite almost surely.
Each may have atoms or unbounded support. We allow infinite means.
The buyer is risk neutral and additive, so the value of a set is the
sum of its item values. Independence lets us fix the other values
without changing the distribution of \(V_i\). We use it both to
simulate many items together (Section~\ref{sec:simulation}) and to
bound revenue when one value is exceptionally large
(Section~\ref{sec:tail}). Nonnegativity lets us bound the value of
an option from below by the contribution of any one item. We will
use this to bound how much the buyer pays for a higher chance of
receiving that item.

\paragraph{Options and revenue.}
An option \((x,p)\) consists of a vector \(x\in[0,1]^m\) of delivery
probabilities and a price \(p\ge0\). The buyer receives item \(i\)
with probability \(x_i\) and has expected utility \(v\cdot x-p\).
For example, in Table~\ref{tab:values} the last option
has gross value three cents at \(v=(3,1)\), and hence utility zero
at a price of three cents. Additivity makes the marginal probabilities
sufficient. The seller can implement any such vector by drawing the
items independently.

A menu \(M\) contains the outside option \((0,0)\), which lets
the buyer walk away without paying. Among options of maximum utility
the buyer pays the highest price, denoted by \(p_M(v)\). Removing other
options while keeping the buyer's choice therefore preserves the payment.
On a finite menu we break any remaining ties in a fixed order. This
makes the chosen allocation a function of the values alone, a property
we use when comparing two choices in Section~\ref{sec:lists}.

We write the expected revenue of the menu and the optimal revenue as
\[
    \Rev_V(M)=\E p_M(V), \qquad R=\sup_M\Rev_V(M).
\]
The supremum ranges over all menus, including infinite ones. We can take
them to be closed. At each \(v\), all options competitive with the
outside option have price at most \(\sum_i v_i\), so compactness gives
both maxima. Taking the closure preserves the supremum of utility and
retains every previously available maximizer. The buyer can always
decline to trade and always gets a preferred option. These are the
participation and incentive constraints in the menu formulation
of~\cite[Definitions~2.3--2.4 and Appendix~B.1]{bgn17}.

We assume \(0<R<\infty\). If \(R=0\), the outside option alone suffices.
If \(R=\infty\), every finite menu earns at most its largest price.
For a distribution with infinite mean and finite optimal revenue, take
one item with \(\Pr(V_1\ge t)=1/t\) for \(t\ge1\). Every price of at
least one earns one, which is optimal by the \technique{single-item revenue
theorem}~\cite[Eq.~(4)]{hn19}.

\paragraph{Counting the options.}
For \(0<\varepsilon<1\), let
\[
 N(m,\varepsilon)=
 \sup_V\ \min\bigl\{|M|:\ M\text{ finite},\
                \Rev_V(M)\ge(1-\varepsilon)R\bigr\},
\]
where \(V\) ranges over the distributions above. The seller may choose
a different menu for each distribution. We count each distinct option
once, including the outside option. Selling at separate prices allows
every subset and thus gives \(2^m\) options. Offering each item alone
allows at most \(m+1\) options including the outside option.

Babaioff et al.~\cite[Definition~2.3]{bgn17} and Hart and
Nisan~\cite[Section~3.2]{hn19} omit \((0,0)\). After dropping unchosen
options other than the outside option, a menu of size \(k\) in their convention
has size \(k+1\) here.

Babaioff et al.~\cite[Definitions~1.2 and~2.4]{bgn17} define
\(C(m,\varepsilon)\) as the least \(k\) for which the supremum of
revenue with \(k\) or fewer nonzero outcomes reaches the target for
every product distribution. Their Theorem~1.1 at loss \(\varepsilon/2\)
guarantees a finite menu attaining our target, so the minimum defining
\(N(m,\varepsilon)\) exists. Attainment implies
\(C(m,\varepsilon)\le N(m,\varepsilon)-1\). Neither \(R=0\) nor
\(R=\infty\) increases their bound. In the latter case the supremum
with a single offer is infinite, since some item has infinite revenue
by repeated application of Theorem~2.1 of~\cite{bgn17}.

To compare options, it will be useful to describe values as in
Table~\ref{tab:values}. We start from the low values and list one
extra value per group. In the table there is one group, so the list
has a single entry, zero or one dollar. We use the list only in the proof.
The buyer simply chooses a menu option.

\section{From Two Items to Many}\label{sec:ideas}

We first explain how to give items in a group the same probability of
delivery. We then show how to form the groups and how to handle the
exceptionally large values that we set aside before grouping.
The last step is to obtain the leading constant.

\paragraph{Comparing the buyer's choices.}
Return to Table~\ref{tab:values}. What if the buyer can choose an
option intended for someone who never got the extra dollar?
For each group we first draw the low values. We select one item in
proportion to its low value, using a fixed item if all low values are
zero. We draw independently across groups conditional on the low values.
We can now add an extra value to the selected item in each group.

Consider the option the buyer would choose without the extra value
in one particular group. Once we fix the low values and the draws
in the other groups, the choice is fixed. It reveals nothing about
which item we selected in this group. If its total low value is positive,
the probability that this option delivers the selected item equals
the fraction of the total low value it delivers in expectation.
In Table~\ref{tab:values} this fraction is three quarters for both
the first and the last option.

\begin{figure}[htbp]
\centering
\small
\setlength{\unitlength}{1pt}
\begin{picture}(408,119)
  \put(0,100){\makebox(408,16){Low values of 3 and 1 cents. The extra dollar falls on item 2.}}
  \put(204,91){\line(0,1){8}}
  \put(99,91){\line(1,0){210}}
  \put(99,91){\vector(0,-1){10}}
  \put(309,91){\vector(0,-1){10}}
  \put(0,39){\color[gray]{.93}\rule{198pt}{40pt}}
  \put(210,39){\color[gray]{.93}\rule{198pt}{40pt}}
  \put(0,59){\makebox(198,16){\textbf{With the extra dollar}}}
  \put(210,59){\makebox(198,16){\textbf{With the extra dollar hidden}}}
  \put(0,43){\makebox(198,16){Option chosen at \((3,101)\)}}
  \put(210,43){\makebox(198,16){Option chosen at \((3,1)\)}}
  \put(99,37){\line(0,-1){10}}
  \put(309,37){\line(0,-1){10}}
  \put(99,27){\line(1,0){210}}
  \put(204,27){\vector(0,-1){10}}
  \put(0,0){\makebox(408,16){Compare both options at the same values \(\boldsymbol{(3,101)}\).}}
\end{picture}
\caption{One draw in the simulation. The buyer can choose the option meant
for lower values. The extra dollar stays on the second item when the buyer
compares the two options.}\label{fig:draw}
\end{figure}
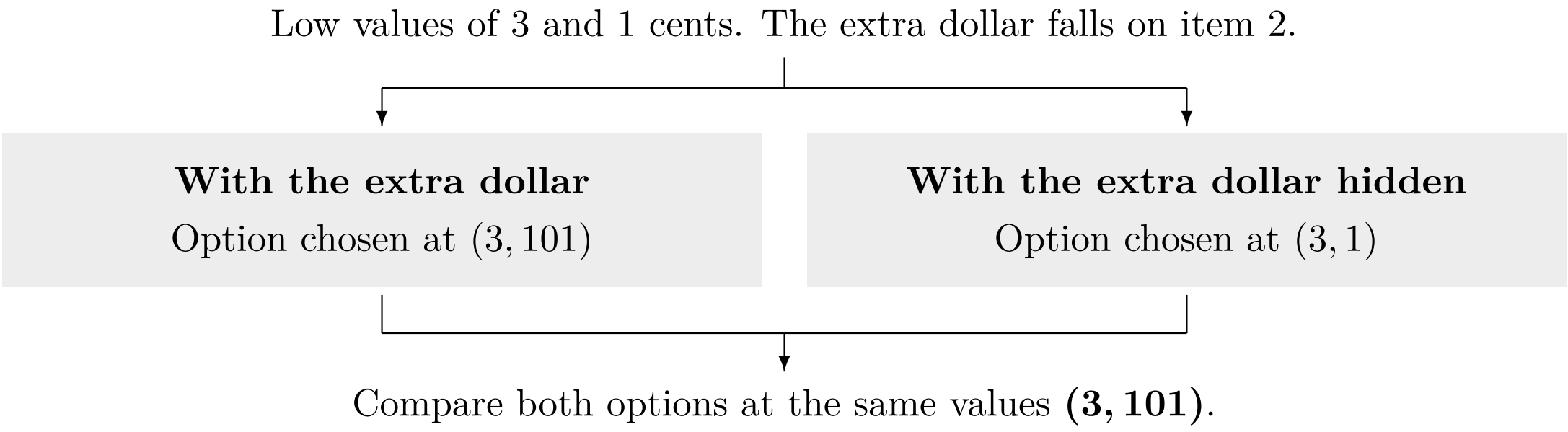

We first discount the prices on the original menu to allow for the
change from the original values to the simulated ones.
For each list we simulate the buyer's choice at these discounted
prices. We use the same low values and selected items for every list.
This lets us compare two choices at the same true values before
averaging over the draws (Figure~\ref{fig:draw}).

We keep only lists with few positive entries. Each gives one option.
In each group we use the average probability that the chosen option
delivers the selected item, subject to the limits described below.
We average the prices paid in the simulation and discount them a
second time to allow for the error in comparing these new options.

The comparison in Lemma~\ref{lem:compare} can be used separately from
the construction in Lemma~\ref{lem:coupling}. The low values may even
be dependent. What matters is the conditional sampling rule above
and the use of the same draws for every list, independently of the
true list. There are two sources of error. One is the fluctuation of
the total low value in each group. The other arises when the buyer
claims an extra value in a group with several items. The choice may
then depend on the selected item. We bound the loss by the group's
expected total low value. Only the groups with a positive entry in
the claimed list incur this second cost.

\paragraph{Forming the groups.}
Following the \technique{core--tails decomposition} of Li and
Yao~\cite[Section~3.1]{ly13}, we set aside exceptionally large values.
Among the remaining values, we simulate a high value by adding an
extra amount to a low value. Items with similar chances of a high value
may have quite different low values~\cite[Section~11]{kms19}.
We round the high values to a finite set and compare each item's
chance of taking a given rounded value with its mean low value.
To bound the ratio we first raise each low value slightly, in
proportion to the item's chance of a high value.

We group items with similar ratios for each rounded value. Given
a rare high value, the chance that it falls on a particular item can
still differ greatly from that item's share of the group's mean low
value. We weight the error in the location probabilities by the chance
that the group receives that high value. Similar ratios make the sum
of these weighted errors small across groups and values. Concentration
of the low totals lets us use realized shares in the draw with little
additional error on average.

We need groups large enough for this concentration, yet small enough that
two high values rarely occur together. A wide gap between low and high
values allows both. In units of optimal revenue, the expected sum after
we set aside exceptionally large values is bounded independently of the
number of items. Among many disjoint intervals, we can discard one at
little cost. With the resulting gap we can bound both the number of groups
and the number of possible extra values per group. Once we choose
the cutoffs as a function of the allowed loss, these bounds depend
only on that loss.

\paragraph{Adding the single-item offers.}
For each item, we record the largest probability with which an option
at or below a price cutoff delivers it~\cite[Section~3]{kms19}. We group
items with similar limits and lower the common probability to the
smallest limit in the group whenever necessary.

When one value is exceptionally large, independence makes it unlikely
that the other values together are comparable. Suppose the probability
limit for this item is \(90\%\). We take a price that nearly maximizes
revenue from selling this item alone at such high values. We offer the
item with certainty at a little less than a tenth of that price.
We omit items with very little probability left to sell. The new offers
together recover the revenue in our upper bound for exceptionally large
values up to a small additive loss.

\paragraph{The leading constant.}
To earn \(99\%\), start with a menu that guarantees \(99.9\%\).
Keep all the low-priced options. For each added single-item offer
we identify an event on which the buyer takes it and a lower bound
on its revenue from that event. Keep the offers with the largest
bounds, up to \(\ceil{(99/99.9)m}\) of them. Their events are disjoint,
and each retained offer still wins on its event. The low-priced
options also keep their guarantee. Thus we retain at least a fraction
\(99/99.9\) of the total guarantee. This version of the \technique{pruning
argument} in~\cite[proof of Proposition~3.1(iii)]{hn19} lets the
algorithm choose which offers to keep without computing their
actual sale probabilities.

For the converse, take the example of Hart and Nisan~\cite[Example~27]{hn17}.
Fix \(\Gamma>1\). Independently for each \(i\), item \(i\) is worth
\(\Gamma^i\) with probability \(\Gamma^{-i}\) and zero otherwise. Separate
sales extract the full expected value \(m\). Anyone paying for
an option would buy all items at the same price, so each option
contributes at most the best bundle revenue~\cite[proof of
Proposition~3.1(i)]{hn19}. This tends to one as \(\Gamma\) grows. Hart
and Nisan~\cite[proof of Theorem~E, p.~1014]{hn19} already note
that the factor \(m\) between separate and bundled revenue is tight
even under independence. The lower bound of \(0.99m\) paid options
follows directly.

\newpage
\section{The Main Theorem}\label{sec:main}

Recall that \(N(m,\varepsilon)\) counts the options needed in the
worst case to earn a \(1-\varepsilon\) fraction of optimal revenue.

\begin{theorem}[Main Theorem]\label{thm:sharp}
For each \(0<\eta<1\) there is a finite \(C_\eta\) with the following
property. For every \(m\ge1\), every distribution in
Section~\ref{sec:model} and every \(\eta\le\varepsilon<1\), the seller
can earn at least \((1-\varepsilon)R\) with at most
\(\ceil{(1-\varepsilon)m/(1-\eta)}\) deterministic single-item offers,
at most one per item, and at most \(C_\eta\) other options including
the outside option. The other options share a partition into at most \(C_\eta\)
groups. Each gives all items in a group the same delivery probability.
The worst-case minimum satisfies
\begin{equation}\label{eq:finite}
 1+\ceil{(1-\varepsilon)m}
 \ \le\ N(m,\varepsilon)\
 \le\ C_\eta+\ceil{\frac{1-\varepsilon}{1-\eta}\,m}.
\end{equation}
\end{theorem}

Taking \(\eta=\varepsilon\) gives \(N(m,\varepsilon)\le m+C_\varepsilon\)
and the menu in Figure~\ref{fig:menu}. Thus \(C(m,\varepsilon)\le
m+C_\varepsilon-1\). In the notation of Babaioff et al.~\cite[p.~4]{bgn17},
\(n=m\) and \(\log\) has base two. Open Problem~1.6 asks:
\textquotedblleft Is it true that for every \(\varepsilon>0\), there
exists \(d(\varepsilon)\) such that \(C(n,\varepsilon)\le
O\bigl(n^{d(\varepsilon)}\bigr)\)? How about \(C(n,\varepsilon)\le
O\bigl(2^{\log^{d(\varepsilon)} n}\bigr)\)?\textquotedblright{}
Both hold with \(d(\varepsilon)=1\).

For each fixed \(0<\varepsilon<1\), dividing~\eqref{eq:finite} by \(m\), first letting
\(m\to\infty\) at fixed \(\eta\) and then letting \(\eta\downarrow0\), gives
\begin{equation}\label{eq:limit}
             \lim_{m\to\infty}\frac{N(m,\varepsilon)}{m}=1-\varepsilon .
\end{equation}

\begin{proof}[Proof of Theorem~\ref{thm:sharp}]
\textit{Upper bound.}
We start at loss \(\eta\) and remove some deterministic single-item
offers. Let \(I\) index all such offers before pruning. We call
the other options, including the outside option, the \emph{group menu}. For
\(S\subseteq I\), let \(M_S\) consist of the group menu and the
single-item offers indexed by \(S\).
The construction in \hyperref[app:size]{Appendix~\ref*{app:size}}
bounds the size of the group menu and its partition by \(C_\eta\).
It gives nonnegative revenue guarantees \(\phi_0\) for the group menu and
\(\phi_i\) for \(i\in I\) such that
\begin{equation}\label{eq:guarantee}
 \Rev_V(M_S)\ge \phi_0+\sum_{i\in S}\phi_i\quad(S\subseteq I),
 \qquad \phi_0+\sum_{i\in I}\phi_i\ge(1-\eta)R .
\end{equation}
Sections~\ref{sec:plan}--\ref{sec:combine} explain the construction.

Set \(r=\ceil{(1-\varepsilon)m/(1-\eta)}\). Keep the offers with the
\(r\) largest guarantees, or all offers if there are fewer. After
padding the list with zeros to length \(m\), its \(r\) largest entries
account for at least an \(r/m\) fraction of the sum. For the retained
set \(S\),
\begin{equation}\label{eq:retain}
 \Rev_V(M_S)\ge \phi_0+\sum_{i\in S}\phi_i
 \ge \frac{1-\varepsilon}{1-\eta}
        \left(\phi_0+\sum_{i\in I}\phi_i\right)
 \ge (1-\varepsilon)R .
\end{equation}

\textit{Lower bound.}
We use the example in~\cite[Example~27]{hn17}.
Fix \(\Gamma>1\). Independently for each \(i\), let \(V_i=\Gamma^i\) with
probability \(\Gamma^{-i}\) and zero otherwise. Separate sales extract
the entire expected value \(m\). For fixed \(m\), the optimal revenue
from a single price for all items tends to one as \(\Gamma\to\infty\).
For any positive price \(p\) at which a sale is possible, let \(i\)
be the first index with \(\sum_{j=1}^i \Gamma^j\ge p\). At least one
item with index \(j\ge i\) must be valuable for a sale to occur.
By the \technique{union bound}, revenue at price \(p\) is at most
\[
   \left(\sum_{j=1}^i \Gamma^j\right)
   \left(\sum_{j=i}^m \Gamma^{-j}\right)\le (1-1/\Gamma)^{-2}.
\]
A price of \(\Gamma\) earns at least one. By the argument of Hart and
Nisan~\cite[Proposition~3.1(i),(iii)]{hn19}, each paid option
contributes at most the best bundle revenue. Indeed, anyone who pays
for it would buy the whole bundle at the same price. Thus a menu
earning \((1-\varepsilon)m\) needs at least
\((1-\varepsilon)m(1-1/\Gamma)^2\) paid options. Let \(\Gamma\to\infty\).
Rounding up and adding one for the outside option gives~\eqref{eq:finite}.
\end{proof}

\paragraph{Deterministic communication.}
Suppose the menu and the tie rule are public. The buyer and the seller
must both learn the price and the allocation probabilities. Let
\(D_{\rm det}(m,\varepsilon)\) be the worst, over distributions in
Section~\ref{sec:model}, of the minimum worst-case number of bits
exchanged by a deterministic protocol implementing an incentive
compatible, individually rational mechanism with nonnegative payments
and expected revenue at least \((1-\varepsilon)R\).

\phantomsection\label{cor:bits}
\begin{communication}
For every \(m\ge1\) and \(0<\varepsilon<1\),
\[
 D_{\rm det}(m,\varepsilon)=\ceil{\log_2 N(m,\varepsilon)} .
\]
For fixed \(\varepsilon\) this is \(\log_2 m+O_\varepsilon(1)\) bits.
For all sufficiently large \(m\), \(\ceil{\log_2 m}\) bits suffice.
\end{communication}

\begin{proof}
We use the outcome count of~\cite[Proposition~A.1]{bgn17}, including
the outside option in the count. The buyer can send the index of the chosen
option. Conversely, a protocol using at most \(b\) bits has at most
\(2^b\) leaves. Since the seller has no private input, each leaf
determines one outcome. Incentive compatibility makes the prescribed
outcome optimal for each type among all attainable outcomes.

The zero type pays zero by participation. Replace all free outcomes
by the outside option. This uses at most \(2^b\) options, and any type previously
paying a positive price can still choose its old outcome. The outside option gives
no more utility than the removed free outcomes, so our tie rule
preserves or increases the payment. The two directions give equality
for each prior and hence in the worst case, since the minimum sizes
are bounded integers. The remaining claims follow from~\eqref{eq:limit}
because \(0<1-\varepsilon<1\).
\end{proof}

\subsection{How we obtain the menu}\label{sec:plan}

Take a finite menu earning almost \(R\) and fix a price cutoff \(L\).
Let \(a_i\) be the best chance of getting item \(i\) for at most \(L\).
A buyer who values that item at \(y\) can secure utility at least
\(a_i y-L\). Raising \(a_i\) could divert buyers from more expensive
offers. To avoid this, we compress the options priced at most \(L\)
subject to a separate limit for each item.

\begin{proposition}[Menu compression with allocation limits]\label{prop:bounded}
Fix \(T,D,L\ge1\) and \(\xi>0\). Let \(X=(X_1,\ldots,X_m)\) consist
of independent values in \([0,T]\) with \(\sum_i\E X_i\le D\).
For each item \(i\) fix a probability limit \(a_i\in[0,1]\).
Let \(M\) be a finite menu in which every option \((x,p)\) satisfies
\(p\le L\) and \(x_i\le a_i\) for each \(i\).
There is a menu \(M'\) satisfying the same limits with
\(\Rev_X(M')\ge\Rev_X(M)-\xi\). Its options give equal probabilities
within each group of a common partition. The numbers of options and
groups are bounded in terms of \(T,D,L,\xi\) alone.
\end{proposition}

\noindent We prove the proposition in \hyperref[app:payments]{Appendix~\ref*{app:payments}}.

Why bound the expected sum? For independent values equally likely
to be zero or one, separate sales earn \(m/2\). Earning at least
\(m/2-1/20\) requires exponentially many
options~\cite[p.~32, footnote~32]{bgn17}. In that example the highest
price under separate sales grows with \(m\).

Even with \(T=L=1\), the number of groups can grow without bound
if we drop the restriction on the expected sum. Let every item be
worth one for sure, set \(H_m=\sum_{i=1}^m 1/i\), and take
\(a_i=1/(iH_m)\). Offering the vector \(a=(a_1,\ldots,a_m)\) at price
one earns one by our tie rule. Consider a group whose largest index
is \(j\). It contains at most \(j\) items, and item \(j\)'s limit
bounds their common probability by \(1/(jH_m)\). Thus each group
contributes at most \(1/H_m\) to the value of any option. Since the
outside option guarantees zero utility, earning \(19/20\) requires at least \(19H_m/20\)
groups. This number diverges with \(m\).

In our application we bound the expected sum by scaling \(R\) to
one and conditioning on all values being below a suitable threshold.

Section~\ref{sec:simulation} describes the distribution we simulate.
Section~\ref{sec:average} shows how to average the buyer's choices
without losing control of deviations. Section~\ref{sec:tail} bounds the
revenue left above the value threshold in terms of the remaining
probabilities \(1-a_i\). Section~\ref{sec:combine} explains how to
recover this revenue with one offer per item.

\section{Simulating the Values Within Each Group}\label{sec:simulation}

In this section and the next we use the values \(X\), menu \(M\)
and limits \(a_i\) of Proposition~\ref{prop:bounded}. We want the sum
of values in a group to reveal almost everything the seller needs to
know about it. We approximate this sum by a nearly constant total of
low values plus one random extra value. The location of the extra
value matters because the buyer can choose
an option intended for someone with no extra value.

\subsection{The distribution we want}

Let \(\mathcal G\) be a partition of the items. Parentheses denote a
group total, for instance \(X(g)=\sum_{i\in g}X_i\) for \(g\in\mathcal G\).
We draw a nonnegative vector \(U=(U_1,\ldots,U_m)\) of low values.
Let \(d=(d_i)_{i=1}^m\) with \(d_i=\E U_i\), so \(d(g)=\E U(g)\).
Conditional on \(U\), draw one index \(I_g\) in each group,
independently across groups, with
\begin{equation}\label{eq:location}
 \Pr(I_g=i\mid U)=\frac{U_i}{U(g)}\quad (i\in g,\ U(g)>0).
\end{equation}
If \(U(g)=0\), choose a fixed index in \(g\). Write \(I=(I_g)_{g\in\mathcal G}\).
Independently of \((U,I)\), draw a list \(Z=(Z_g)_{g\in\mathcal G}\)
of nonnegative extra values, one per group.
For a possible realization \(z=(z_g)_{g\in\mathcal G}\), let \(Y(z)\) be the
simulated vector of item values. Write \(\ind_A\) for the indicator
of an event \(A\). We set
\[
 Y_i(z)=U_i+z_g\ind_{\{I_g=i\}}\quad(i\in g),\qquad
 Y=Y(Z),\qquad k(z)=|\{g:z_g>0\}|.
\]
Thus \(k(z)\) counts the groups with a positive extra value.
We couple \(X\) and \(Y\), that is, we draw them on the same probability
space with their prescribed laws. Using \(\norm{\cdot}\) for the sum
of absolute values, we measure the two errors by
\[
 e_0=\E\norm{X-Y},\qquad
 \Delta=\sum_{g\in\mathcal G}\E|U(g)-d(g)|.
\]
The first error controls changes to the value of any option.
The second measures the fluctuation of the low totals around their
means. We want both errors small. We also want to keep only lists
with few positive entries while rarely discarding the true list.

\begin{lemma}\label{lem:coupling}
Fix an error tolerance \(0<\rho<1\), a bound \(\lambda>0\) on the
probability of discarding a list, and a tolerance \(\nu>0\) for
differences in the limits within a group. There exist a coupling as
above, an integer \(K\ge1\), and a number \(b>0\) such that
\begin{equation}\label{eq:four}
 e_0\le\rho,\qquad \Delta\le\rho,\qquad
 \Pr(k(Z)>K)\le\lambda,\qquad Kb\le\rho .
\end{equation}
Each group with at least two items has expected low total \(d(g)\le b\).
In each group the \(a_i\)'s differ by at most \(\nu\).
The number of groups, the number of possible values of each \(Z_g\),
and \(K\) are bounded in terms of \(T,D,\rho,\lambda,\nu\) alone.
\end{lemma}

\noindent\hyperref[app:coupling]{Appendix~\ref*{app:coupling}} constructs
the coupling and proves all four bounds.
The last two group conditions serve different purposes. The bound on
\(d(g)\) controls the cost of a buyer claiming an extra value. The
option chosen may then depend on the location of that value, but we
keep only lists with at most \(K\) positive entries. We can therefore
afford to lose the entire expected low value of each such group with
several items. The bound on the spread of the \(a_i\)'s will let us
give the group a common delivery probability without exceeding any
individual limit.

\subsection{How to choose the location}

Suppose a group has a single high value. Fix that value and consider
two ways to choose its location. We could select item \(i\)
in proportion to its mean low value \(d_i\), before seeing any low
values. For~\eqref{eq:location} we must select it in proportion to the
realized value \(U_i\). Individual low values need not concentrate.
What matters is that their sum does. If \(U(g)=d(g)>0\) almost surely,
the two rules give exactly the same probability to every item after
averaging over \(U\).

We round the high values and group items with similar ratios of the
probability of each rounded value to the mean low value. This controls
the location error after weighting by the probability of each rounded
value in the group, as in~\eqref{eq:ratios}. A small addition to each
low value proportional to the chance of a high value keeps the ratios
bounded. We split each group before its total mean gets too large.
This keeps two high values from occurring together too often and makes
it inexpensive to redraw the low values when we change the location.

The order of the choices matters. We first fix the threshold for high
values. This bounds the number of groups we need. Only then do we set
the upper limit on low values, small enough for the group totals to
concentrate. We discard the values between these thresholds. Since
the sum of the means is bounded, one of a bounded number of disjoint
intervals costs little to discard.

\section{Averaging the Buyer's Choices}\label{sec:average}

We prove the comparison underlying Proposition~\ref{prop:bounded}.
We compare the buyer's choices in the simulation before assigning a
common probability of delivery to all items in each group.

\subsection{A price discount}\label{sec:discount}

We use the \technique{price discount argument} of~\cite[Section~7]{kms19} with
one modification. A reference option of price \(p\) may fall short of
the maximum utility by at most \(\delta\ge0\). Suppose that each option's
gross value changes by at most \(e\ge0\). We then multiply all prices by
\(1-\theta\), where \(0<\theta<1\). If the buyer chooses an option whose
original price was \(p'\), then
\begin{equation}\label{eq:discount}
      (1-\theta)p'\ge (1-\theta)p-\frac{\delta+2e}{\theta}.
\end{equation}
Indeed, after the values change but before the discount, the new choice
beats the reference by at most \(\delta+2e\). The discount adds
\(\theta(p'-p)\) to this advantage, which must then be nonnegative.

Let \(M_1\) be the menu \(M\) with all prices multiplied by \(1-\theta\).
Changing the values from \(X\) to \(Y\) changes the gross value of
every option by at most \(\norm{X-Y}\). Using the original choice as
reference in~\eqref{eq:discount} gives
\begin{equation}\label{eq:firstdiscount}
       \Rev_Y(M_1)\ge (1-\theta)\Rev_X(M)-2e_0/\theta .
\end{equation}

\subsection{One option for each list of extra values}\label{sec:lists}

For each possible list \(s\) of extra values, let \((x^s,p^s)\) be the
option chosen by \(Y(s)\) on \(M_1\). The choice is random because it
depends on \((U,I)\). We use the same \((U,I)\) for all lists, as in
Figure~\ref{fig:draw}. For fixed \(s\), we average the probability of
delivering the selected item in each group and the price paid. This
gives a vector \(q^s=(q_g^s)_{g\in\mathcal G}\) and a price \(\bar p^s\),
where
\[
     q_g^s=\E_{U,I}x^s_{I_g},\qquad \bar p^s=\E_{U,I}p^s .
\]
We retain the lists \(s\) with \(k(s)\le K\) and include the outside
option separately.

The buyer with true list \(z\) may choose the option for any retained
list \(s\). To compare these choices, we use the vector of group
values \(W(z)\) with entries \(W_g(z)=d(g)+z_g\).
The next bound applies even if
\(z_g>0\) and \(s_g=0\). It uses only the conditional draws in
Section~\ref{sec:simulation} and the bounds on group means. In particular
the coordinates of \(U\) may be dependent.

\begin{lemma}\label{lem:compare}
For every possible list \(z\) and every retained list \(s\),
\begin{equation}\label{eq:compare}
 \left|\E_{U,I}\bigl[Y(z)\cdot x^s\bigr]-W(z)\cdot q^s\right|
       \le\Delta+Kb .
\end{equation}
\end{lemma}

\begin{proof}
The extra value in group \(g\) contributes exactly \(z_g q_g^s\) in
expectation because the item carrying the true extra value is the very
item at which we average \(x^s\). We need only compare
\(\E_{U,I}\sum_{i\in g}U_i x_i^s\) with \(d(g)q_g^s\).

Suppose \(s_g=0\). Conditional on \(U\) and the indices \(I_{-g}\)
outside \(g\), the simulated value vector \(Y(s)\) is fixed. So is \(x^s\),
by the fixed tie rule. The conditional independence in~\eqref{eq:location}
then gives the identity
\begin{equation}\label{eq:hidden}
       \sum_{i\in g}U_i x_i^s
          = U(g)\,\E[x^s_{I_g}\mid U,I_{-g}] .
\end{equation}
It also holds at \(U(g)=0\). Replacing \(U(g)\) by \(d(g)\) costs at
most \(\E|U(g)-d(g)|\) in expectation. This covers the deviation in
which the buyer hides a high value, since the argument uses only
\(s_g=0\). For a singleton the same identity holds for every \(s_g\).

If \(s_g>0\) and \(g\) contains several items, \(x^s\) can depend on
\(I_g\). Both quantities we compare lie in \([0,d(g)]\), so the error
is at most \(b\). There are at most \(K\) such groups, giving the
bound~\eqref{eq:compare}.
\end{proof}

For each draw of \((U,I)\), a buyer of type \(Y(z)\) could take the
option chosen by \(Y(s)\). If \(z\) is retained, averaging this utility
comparison and applying Lemma~\ref{lem:compare} to both choices yields
\begin{equation}\label{eq:incentive}
 W(z)\cdot q^z-\bar p^z
 \ge W(z)\cdot q^s-\bar p^s-2(\Delta+Kb)
 \qquad\text{for every retained }s.
\end{equation}
The inequality holds against the outside option as well, since its
utility is always zero. With a fresh draw for the alternative list \(s\),
the extra value in group \(g\) could fall on a different item from the
one used to define \(q_g^s\).

\subsection{Returning to the original items}

To turn the averaged options into a menu, we give every item in a group
the same delivery probability. We reduce it to the smallest limit in
that group if necessary. This costs at most \(\nu\) in probability per
item, hence at most \(\nu D\) in expected gross value. We then discount
the averaged prices once more.

The buyer sees \(X\) and may choose a different option from the one
for \(Z\). The change in gross value of any option is bounded by the
same sum of errors in the group totals and in the delivery probabilities.
We can thus use~\eqref{eq:discount} even for the option the buyer
selects. In \hyperref[app:payments]{Appendix~\ref*{app:payments}} we
combine the two discounts and count the retained lists.

\section{Revenue from Exceptionally Large Values}\label{sec:tail}

We return to the original values \(V\). In this section and the next
we divide all values and prices by \(R\), so that optimal revenue is
one. Write \(V_{\max}=\max_i V_i\). For \(t\ge0\) let
\[
       R_i(t)=\sup_{r\ge t} r\Pr(V_i\ge r).
\]
This is the supremum of the revenues from pricing item \(i\) alone
at or above \(t\). Separate sales allow every subset of items, so
the seller can approach the sum of the individual suprema. Since the
optimal revenue is one and \(R_i(0)\ge t\Pr(V_i\ge t)\), we get
\begin{equation}\label{eq:separate}
       \sum_i R_i(0)\le1,\qquad
       \sum_i\Pr(V_i\ge t)\le 1/t\quad(t>0).
\end{equation}

Fix a finite menu \(M\), a price cutoff \(L\ge1\), and a value
threshold \(T\ge1\). Let
\[
 a_i=\max\{x_i:(x,p)\in M,\ p\le L\}.
\]
The outside option ensures that this maximum exists. We show that on
the event \(V_{\max}\ge T\), the contribution from item \(i\) can be
bounded using only the remaining probability \(1-a_i\). To sum this
bound we must also control the values of all items other than a largest
one. Their unconditional means may be infinite.

\subsection{The other items}

For \(T\ge1\) put \(S_T=\sum_i\min\{V_i,T\}\) and \(D_T=6+\log T\).
The logarithm is natural. We use the following bounds both to choose the
price cutoff and to estimate the revenue of the new single-item offers.

\begin{lemma}\label{lem:moments}
For every \(T\ge1\),
\begin{align}
 \E S_T &\le D_T,\qquad \E S_T^2\le D_T^2+TD_T,
                  \qquad \Pr(V_{\max}\ge T)\le 1/T,\label{eq:moments}\\
 \E\left[\ind_{\{V_{\max}\ge T\}}\left(\sum_iV_i-V_{\max}\right)\right]
       &\le \frac{D_T+1/2}{T}.\label{eq:others}
\end{align}
\end{lemma}

\begin{proof}
We first control the value below the truncation point. Then we remove
a largest item and bound the contribution of the others, including
their excess above \(T\). Write \(y_+=\max\{y,0\}\) for the positive
part of a real number \(y\).

\textit{The truncated sum.}
Independence and \(\min\{V_i,T\}^2\le T\min\{V_i,T\}\) give
\(\Var(S_T)\le T\E S_T\).
To bound \(\E S_1\), we use the fact that the seller could offer
all items together. Let \(\bar S_1=\E S_1\). If \(\bar S_1>0\), a price
of \(\bar S_1/2\) sells whenever \(S_1\ge\bar S_1/2\).
\technique{Chebyshev's inequality} at \(T=1\) therefore gives
\[
  1\ge \frac{\bar S_1}{2}\Pr(S_1\ge\bar S_1/2)
    \ge \frac{\bar S_1}{2}\left(1-\frac{4}{\bar S_1}\right).
\]
Thus \(\E S_1\le6\), also when \(\bar S_1=0\). The \technique{tail integral formula}
and~\eqref{eq:separate} give
\[
  \E S_T=\E S_1+\int_1^T\sum_i\Pr(V_i>t)\,dt
       \le 6+\log T=D_T .
\]
The variance bound now gives the second moment in~\eqref{eq:moments},
and the \technique{union bound} gives the probability there.

\textit{After removing a largest item.}
Let \(i^*\) be an index attaining \(V_{\max}\), breaking ties by index.
On \(V_{\max}\ge T\), an item \(i\ne i^*\) can contribute only if
another value reaches \(T\). This last event is independent of \(V_i\),
whereas the event \(i\ne i^*\) need not be. Thus
\[
 \E\!\left[\ind_{\{V_{\max}\ge T\}}
        \sum_{i\ne i^*}\min\{V_i,T\}\right]
 \le \sum_i \E\min\{V_i,T\}\sum_{j\ne i}\Pr(V_j\ge T)
 \le \frac{D_T}{T}.
\]
For the excess above \(T\), let \(n_t\) count the items worth more than
\(t\). At each height \(t\ge T\), removing a largest item leaves
exactly \((n_t-1)_+\) such items. Whenever there is a remaining item, we can pair it
with the removed item. By independence and~\eqref{eq:separate},
\[
 \E (n_t-1)_+\le \E\binom{n_t}{2}
 =\sum_{i<j}\Pr(V_i>t)\Pr(V_j>t)\le\frac{1}{2t^2}.
\]
The excess vanishes off \(V_{\max}\ge T\). By \technique{Tonelli's theorem},
\[
 \E\sum_{i\ne i^*}(V_i-T)_+
   =\int_T^\infty \E(n_t-1)_+\,dt\le\frac{1}{2T},
\]
which gives~\eqref{eq:others}.
\end{proof}

\subsection{The effect of a low-priced option}

Even if the buyer takes a very expensive option, the seller must give
at least as much utility as the best low-priced alternative. We apply
this restriction to a single value while fixing the other values.

\begin{lemma}\label{lem:tail}
For every finite menu \(M\) and \(L,T\ge1\), with \(a_i\) as above,
\begin{equation}\label{eq:tail}
  \E\!\left[p_M(V)\ind_{\{V_{\max}\ge T\}}\right]
   \le \sum_i(1-a_i)R_i(T)+\frac{L+D_T+1/2}{T}.
\end{equation}
\end{lemma}

\begin{proof}
We bound what the seller can charge for raising the delivery
probability of one item above \(a_i\). Each increase in probability
will have a threshold price. We then average these prices while
holding the other values fixed.

\textit{Utility above the low-price guarantee.}
Fix \(i\) and the vector \(v_{-i}\) of other values. Write \(y\) for
the value of item \(i\). The buyer's utility \(u(y)\) is the maximum
of finitely many affine functions of \(y\). Its right derivative
\(\beta(y)\) is the largest slope among the maximizing options.
The highest-priced maximizer need not have the largest slope.
We only need the upper bound \(\beta(y)\) on the probability of
delivering item \(i\), which holds even at a tie.

An option attaining \(a_i\) costs at most \(L\), and the other values
are nonnegative. Thus \(u(y)\ge a_i y-L\). Once the slope of \(u\)
exceeds \(a_i\), convexity keeps it above \(a_i\). For the excess
slope \(f(y)=(\beta(y)-a_i)_+\) we obtain
\begin{equation}\label{eq:envelope}
       u(y)\ge a_i y-L+\int_T^y f(t)\,dt \qquad (y\ge T).
\end{equation}
Indeed, if the slope never exceeds \(a_i\) on \([T,y]\), the integral
vanishes. Otherwise let \(y_0\) be the first point in this interval
with \(\beta(y_0)>a_i\). It exists because the right derivative is a
step function with finitely many jumps. We use the low-price guarantee
at \(y_0\) and integrate the excess slope from \(y_0\) to \(y\).
Before \(y_0\) the integrand is zero.

\textit{The price of each increase.}
Put mass \(f(T)\) at \(T\) and the size of each later jump of \(f\)
at its location. The resulting measure \(\sigma_i\) depends only on
\(v_{-i}\) and the fixed menu. Its total mass is at most \(1-a_i\)
because \(\beta\le1\). A jump of size \(c\) at \(r\in[T,y]\)
adds \(cy\) to \(y f(y)\) and \(c(y-r)\) to the integral.
Summing the contributions, including any jump at \(y\), gives
\[
       y f(y)-\int_T^y f(t)\,dt=\int_{[T,y]}r\,d\sigma_i(r).
\]
The gross value of the chosen option is at most
\(y\beta(y)+\sum_{j\ne i}v_j\). Payment is gross value less utility.
Using~\eqref{eq:envelope} and \(\beta(y)-a_i\le f(y)\), we conclude
\begin{equation}\label{eq:conditional}
       p_M(y,v_{-i})\le L+\sum_{j\ne i}v_j+
                       \int_{[T,y]}r\,d\sigma_i(r) \qquad(y\ge T).
\end{equation}

\textit{Averaging over the largest value.}
On \(V_{\max}\ge T\) we apply~\eqref{eq:conditional} to one largest
item, breaking ties by index. Lemma~\ref{lem:moments} bounds the
expected contribution of the first two terms on this event by
\((L+D_T+1/2)/T\).

For the integral, conditioning on \(i\) being largest could change
the law of \(V_i\). Since the integral is nonnegative, we can instead
sum over every \(i\) with \(V_i\ge T\). Conditional on \(V_{-i}\) the
measure \(\sigma_i\) is fixed, and independence leaves the law of
\(V_i\) unchanged. Each mass at \(r\) contributes whenever \(V_i\ge r\),
including equality. This accounts for atoms at \(T\) and at all later
thresholds. The conditional contribution of item \(i\) is therefore
\[
 \E\!\left[\int_{[T,\infty)}r\ind_{\{V_i\ge r\}}\,d\sigma_i(r)
              \,\middle|\,V_{-i}\right]
 =\int_{[T,\infty)}r\Pr(V_i\ge r)\,d\sigma_i(r)
 \le (1-a_i)R_i(T). \qedhere
\]
\end{proof}

\section{Combining the Two Parts of the Menu}\label{sec:combine}

For the revenue guarantees in~\eqref{eq:guarantee}, we choose a price
cutoff \(L\) and a value threshold \(T\). Lemma~\ref{lem:tail} gives a small
error when \(L\) is small relative to \(T\).
Yet buyers with all values below \(T\) might pay more than \(L\).

We choose a third cutoff \(L'\) much larger than \(T\). When all values
are below \(T\), the second moment bound in Lemma~\ref{lem:moments}
controls revenue from prices above \(L'\). For prices in \((L,L']\)
we use the fact that total revenue is at most one. We can choose a
finite list of disjoint price intervals in advance, so that at least
one contributes little revenue.

We apply Proposition~\ref{prop:bounded} to the options priced at most
\(L\), conditional on all values being below \(T\). We scale the prices
and delivery probabilities of the compressed menu down by the same
factor. This preserves choices within the menu and leaves every
delivery probability strictly below one. Item \(i\) still has delivery
probability at most \(a_i\) in each option.
A buyer who values this item far more than all the others can therefore
be induced to pay for the remaining probability \(1-a_i\). We offer
the item alone with certainty at a little less than \(1-a_i\) times a
price that nearly attains \(R_i(T)\). We omit offers for which the
remaining probability is too small. All new prices exceed \(L\), so
a buyer who switches to a new offer pays more.
For the choice of cutoffs and the full proof,
see \hyperref[app:size]{Appendix~\ref*{app:size}}.

\section{Computing the Menu}\label{sec:algorithm}

Theorem~\ref{thm:sharp} bounds the number of groups but does not tell
the seller which items to put together. Even for two groups there
are exponentially many choices. We search over partitions by keeping
track of what a buyer values in each group and what the seller can
still earn from each item alone.

\begin{theorem}[Computing a near-optimal menu]\label{thm:algorithm}
Suppose each marginal distribution is given by a finite list of
rational values and probabilities. Let \(B\) be the total binary
input length, including rational \(0<\eta\le\varepsilon<1\).
A deterministic algorithm computes a rational menu meeting the
revenue, size and grouping guarantees of Theorem~\ref{thm:sharp}
in \(f(1/\eta)B^{O(1)}\) bit operations. The function \(f\) is
computable and the exponent of \(B\) is absolute.
\end{theorem}

Taking \(\eta=\varepsilon\) gives an efficient polynomial-time
approximation scheme. We use one \(C_\eta\) throughout, large enough
for both constructions. The time bound includes writing the menu.
Given the buyer's values, one can compare all the options in time
polynomial in the menu length and the bit length of those values.
The algorithm never lists the joint support, which can have \(2^m\)
points even when every input list has length two.

\paragraph{What to optimize.}
We use a computable revenue scale, then try a list of price and value
cutoffs \(L,T\) as in Section~\ref{sec:combine}. Its length depends
only on \(\eta\). In these units
write \(\widetilde V_i\) for item \(i\)'s value, \(\pi\) for the probability that
all values are below \(T\), and \(X\) for the value vector conditional
on this event. The contribution available from selling item \(i\) at
a high price is \(w_i=\max_{z\ge T}z\Pr(\widetilde V_i\ge z)\). For each cutoff
pair, Proposition~\ref{prop:bounded} gives a bound \(G\) on the number
of groups.

An assignment sends each item to a group. For group \(j\), write
\(\bar X_j\) for the sum of its \(X_i\)'s and \(b_j\) for the sum of its
\(w_i\)'s. In a menu \(A\) priced at most \(L\), all items in group
\(j\) have the same delivery probability in any one option. We choose
a common upper limit \(u_j\) on this probability across options.
With \(\bar X=(\bar X_1,\ldots,\bar X_G)\), our objective is
\begin{equation}\label{eq:score}
                  \pi\Rev_{\bar X}(A)+\sum_{j=1}^G(1-u_j)b_j .
\end{equation}
The first term values the group menu. The second credits the
probability left for individual sales, as in the modified revenue
objective of~\cite[Section~6.2, Definitions~6.4--6.5]{kms19}.
The proof of~\eqref{eq:targets}
and Proposition~\ref{prop:bounded} show that some assignment admits
a score close to optimal revenue. For a fixed menu and limits, the
assignment matters only through the laws of the \(\bar X_j\)'s and the
sums \(b_j\).

\paragraph{Why preserve the mean?}
Suppose every item is worth \(1/m\) for sure. Rounding down on a fixed
grid can erase the entire value of the bundle. Instead we split the
probability of each value between adjacent grid points, preserving
its mean. We compute the resulting laws exactly. Independent rounding
errors have mean zero, and their variances add. The bound on the
expected sum in Proposition~\ref{prop:bounded} therefore lets us keep
a fixed grid as \(m\) grows. We also truncate the rounded totals.
A small price discount covers changes in the buyer's choice.

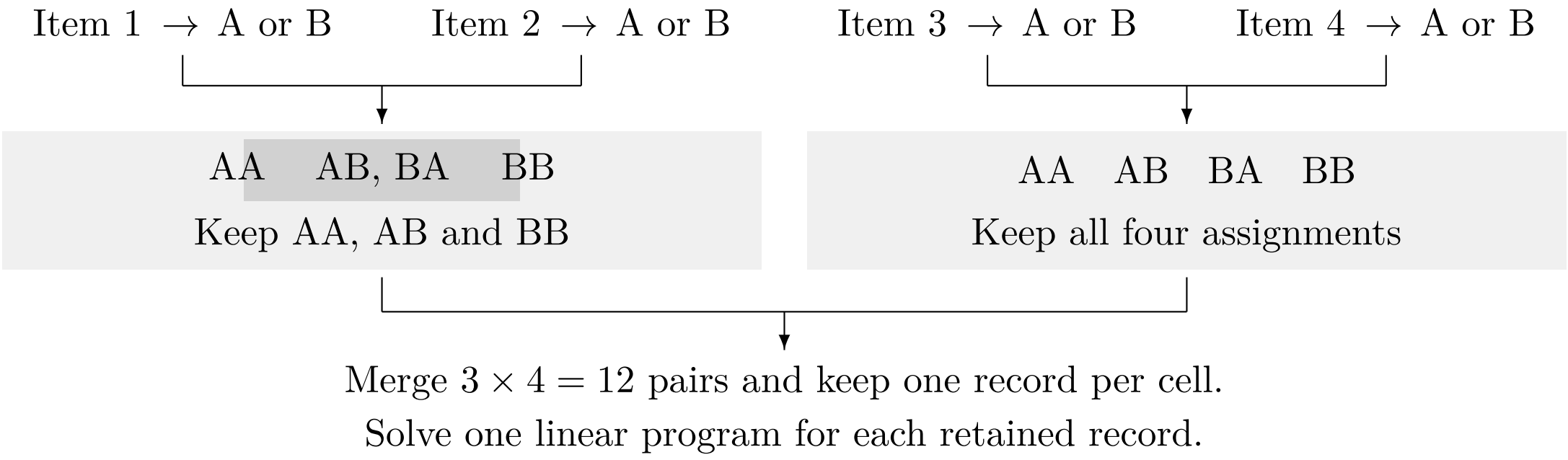
\begin{figure}[htbp]
\centering
\small
\setlength{\unitlength}{1pt}
\newcommand{\itemleaf}[2]{%
  \put(#1,107){\makebox(94,15){Item #2 \(\,\to\,\mathrm A\) or \(\mathrm B\)}}}
\begin{picture}(408,124)
  \itemleaf{0}{1}\itemleaf{104}{2}\itemleaf{210}{3}\itemleaf{314}{4}
  \multiput(47,98)(104,0){2}{\line(0,1){8}}
  \multiput(257,98)(104,0){2}{\line(0,1){8}}
  \put(47,98){\line(1,0){104}}\put(257,98){\line(1,0){104}}
  \put(99,98){\vector(0,-1){10}}\put(309,98){\vector(0,-1){10}}
  \put(0,50){\color[gray]{.94}\rule{198pt}{36pt}}
  \put(210,50){\color[gray]{.94}\rule{198pt}{36pt}}
  \put(63,68){\color[gray]{.82}\rule{72pt}{16pt}}
  \put(0,68){\makebox(198,16){\(\mathrm{AA}\quad\;
    \mathrm{AB},\,\mathrm{BA}\quad\ \mathrm{BB}\)}}
  \put(210,68){\makebox(198,16){\(\mathrm{AA}\quad\mathrm{AB}\quad
    \mathrm{BA}\quad\mathrm{BB}\)}}
  \put(0,51){\makebox(198,16){Keep AA, AB and BB}}
  \put(210,51){\makebox(198,16){Keep all four assignments}}
  \put(99,39){\line(0,1){9}}\put(309,39){\line(0,1){9}}
  \put(99,39){\line(1,0){210}}\put(204,39){\vector(0,-1){10}}
  \put(0,13){\makebox(408,15){Merge \(3\times 4=12\) pairs and keep one record per cell.}}
  \put(0,0){\makebox(408,13){Solve one linear program for each retained record.}}
\end{picture}
\caption{Four items and two groups. AB assigns the first item of
a pair to A and the second to B. For items 1 and 2 the records for
AB and BA fall in the same cell (shaded). Keeping AB removes four
assignments before the final merge.}\label{fig:search}
\end{figure}

\paragraph{Which assignments to keep.}
We put the items at the leaves of a balanced binary tree. At each
node we record the law of the rounded, truncated total in each group
and its sum of high-price revenues. To combine two assignments, we
convolve their laws and add their revenue sums. We partition the
possible records into cells and keep one actual assignment per
occupied cell (Figure~\ref{fig:search}).

At a given height we divide the error budget among subtrees in
proportion to their weights. Each item contributes its high-price
revenue plus \(L\) times its chance of a positive rounded value to
the weight of its subtree. The weight bounds each group's
revenue sum and \(L\) times the probability of each positive total. We omit the
zero atom since the other probabilities determine it. Thus the
weight cancels when we count cells. The bound at a fixed height is
independent of \(m\). It grows polynomially with the height for
fixed precision, while the number of nodes falls geometrically.
The total number of record operations is linear in \(m\) for
fixed precision.

\paragraph{What remains at the root.}
We reserve half the search error for the root, so only a constant
number of records survive there. For each we solve a linear program with
one report per vector of grid totals. The numbers of variables
and constraints depend only on \(\eta\). The program chooses the
group menu and its probability limits together. We recover the
assignment, add the single-item offers and apply~\eqref{eq:retain}
using the computed revenue guarantees.
\hyperref[app:algorithm]{Appendix~\ref*{app:algorithm}} gives
Algorithm~\ref{alg:menu} and proves Theorem~\ref{thm:algorithm}.

\section{Discussion}\label{sec:discussion}

How large must the additive constant be? Suppose \(N(m,\varepsilon)
\le m+C_\varepsilon\) for every \(m\). Taking \(m=\lfloor1/\varepsilon\rfloor\)
in Theorem~1.5 of~\cite{bgn17} gives \(C_\varepsilon\ge
2^{\Omega(1/\varepsilon)}\), even for the target of approximating
separate sales. We obtain the stronger bound
\begin{equation}\label{eq:overhead}
 \liminf_{\varepsilon\downarrow0}
 \frac{\varepsilon^2\ln C_\varepsilon}{\ln(1/\varepsilon)}
       \ge \frac1e .
\end{equation}
No restriction on the structure of the menu is needed here.

\paragraph{When does one bundle suffice?}
Consider the binary example of~\cite[pp.~31--32]{bgn17}, allowing
any fixed probability \(p\in(0,1)\) of value one. Each item is worth
one with probability \(p\) and zero otherwise, independently. Separate
sales earn the full expected value \(mp\). The transition from
exponentially many options to a single bundle price occurs at
relative loss
\[
                 \sqrt{\frac{1-p}{p}\frac{\ln m}{m}} .
\]
For every fixed \(0<a<1\), a loss of \(a\) times this quantity
requires exponentially many options. For every fixed \(a>1\),
one bundle price and the outside option suffice at that loss for all large \(m\).

We couple two types of the same buyer. The first values each item
with a slightly smaller probability. A \technique{change of measure} shows that
it must still receive most of the items it values. We turn some zeros
into ones to obtain a type with the original distribution. If the first
type received too many items it did not value, the second could imitate
it and keep too much utility. The choice must therefore reveal
information about many items. Lemma~\ref{lem:binary} in
\hyperref[app:binary]{Appendix~\ref*{app:binary}} makes this precise.
For each fixed \(p\) the binary family alone needs an additive
constant whose logarithm has order \(\varepsilon^{-2}\ln(1/\varepsilon)\).

\paragraph{When can a linear menu suffice?}
Adding worthless items to the binary example yields another
restriction. For any sequence \(0<\varepsilon_m<1\) with
\(N(m,\varepsilon_m)=O(m)\),
\begin{equation}\label{eq:vanishing}
 \liminf_{m\to\infty}
   \varepsilon_m\sqrt{\frac{\ln m}{\ln\ln m}}\ge\frac{1}{\sqrt{2e}} .
\end{equation}
We derive both~\eqref{eq:overhead} and~\eqref{eq:vanishing} in
\hyperref[app:binary]{Appendix~\ref*{app:binary}}.

\paragraph{How large is the upper bound?}
We can take \(C_\varepsilon\) and the running-time factor
\(f(1/\varepsilon)\) to be at most a tower of twos of height
\((1/\varepsilon)^{O(1/\varepsilon)}\). Each successive gap in
the proof of Lemma~\ref{lem:coupling} adds at most a constant
number of levels. We give the calculation at the end of
\hyperref[app:growth]{Appendix~\ref*{app:algorithm}}.
The lower bound in~\eqref{eq:overhead} is a single exponential
and concerns menu size alone.

\paragraph{Open question.}
Can we obtain, uniformly in \(m\) as \(\varepsilon\downarrow0\),
\[
 N(m,\varepsilon)\le m+
        \exp\!\bigl(O(\varepsilon^{-2}\ln(1/\varepsilon))\bigr)?
\]
This would match the order of the exponent in~\eqref{eq:overhead}
and make a sufficiently large constant times
\(\sqrt{\ln\ln m/\ln m}\) sufficient for linear menu size.
Can the same bound on the extra options also bound the number of
groups in Theorem~\ref{thm:sharp}?

\section*{AI Use Statement}
\addcontentsline{toc}{section}{AI Use Statement}

We used generative AI tools, including Codex and Claude, to search
the literature, develop the menu construction and the algorithm,
and look for counterexamples to intermediate claims. These tools
also helped us draft and review the proofs and write Python code.

We worked through the arguments ourselves and developed the economic
interpretation of the results. We found the original manuscript and
the early drafts difficult to follow, so we rewrote the entire paper
with the help of these tools.

We used linear programming to compare two ways of placing an extra
value within a group. One picks an item uniformly. The other picks
an item in proportion to its low value, as in
Section~\ref{sec:simulation}. In a separate example with four items,
we used exact rational arithmetic to check the incentive inequalities
in Section~\ref{sec:average} for all \(81\) pairs of true and reported
lists of extra values.

We also tested the search in Section~\ref{sec:algorithm} on five small
instances, including the one in Figure~\ref{fig:search}. We enumerated
all assignments to two groups and checked how closely the retained
records approximated each assignment. We used SymPy to check algebraic
identities and the solvers Z3 and cvc5 to check four scalar inequalities.
The proofs of Theorems~\ref{thm:sharp} and~\ref{thm:algorithm} do
not rely on these computations.

We plan to release an explanatory video and formal proofs in Lean.

\clearpage
\begingroup
\small
\bibliographystyle{alpha}
\bibliography{references}

@article{ly13,
  author  = {Xinye Li and Andrew Chi-Chih Yao},
  title   = {On Revenue Maximization for Selling Multiple Independently Distributed Items},
  journal = {Proceedings of the National Academy of Sciences},
  volume  = {110},
  number  = {28},
  pages   = {11232--11237},
  year    = {2013},
  note    = {\href{https://doi.org/10.1073/pnas.1309533110}{Journal version}}
}

@inproceedings{bilw14,
  author    = {Moshe Babaioff and Nicole Immorlica and Brendan Lucier and S. Matthew Weinberg},
  title     = {A Simple and Approximately Optimal Mechanism for an Additive Buyer},
  booktitle = {Proceedings of the 55th Annual IEEE Symposium on Foundations of Computer Science (FOCS)},
  pages     = {21--30},
  year      = {2014},
  note      = {\href{https://doi.org/10.1109/FOCS.2014.11}{Proceedings version}.
               \href{https://arxiv.org/abs/1405.6146}{Full version} (numbering used here)}
}

@inproceedings{ddt14,
  author    = {Constantinos Daskalakis and Alan Deckelbaum and Christos Tzamos},
  title     = {The Complexity of Optimal Mechanism Design},
  booktitle = {Proceedings of the 25th Annual ACM-SIAM Symposium on Discrete Algorithms (SODA)},
  pages     = {1302--1318},
  year      = {2014},
  note      = {\href{https://doi.org/10.1137/1.9781611973402.96}{Proceedings version}.
               \href{https://arxiv.org/pdf/1211.1703}{Full version} (numbering used here)}
}

@misc{llw26,
  author = {Boyu Liu and Zhengyang Liu and Zihe Wang},
  title  = {Optimal Multi-Item Auctions with {I.I.D.} Values},
  year   = {2026},
  note   = {\href{https://arxiv.org/pdf/2610.11051v2}{arXiv:2610.11051v2}}
}

@article{ddt17,
  author  = {Constantinos Daskalakis and Alan Deckelbaum and Christos Tzamos},
  title   = {Strong Duality for a Multiple-Good Monopolist},
  journal = {Econometrica},
  volume  = {85},
  number  = {3},
  pages   = {735--767},
  year    = {2017},
  note    = {\href{https://doi.org/10.3982/ECTA12618}{Journal version}.
             \href{https://arxiv.org/abs/1409.4150}{Full version} (numbering used here)}
}

@inproceedings{gon18,
  author    = {Yannai A. Gonczarowski},
  title     = {Bounding the Menu-Size of Approximately Optimal Auctions via Optimal-Transport Duality},
  booktitle = {Proceedings of the 50th Annual ACM SIGACT Symposium on Theory of Computing (STOC)},
  pages     = {123--131},
  year      = {2018},
  note      = {\href{https://doi.org/10.1145/3188745.3188786}{Proceedings version}.
               \href{https://arxiv.org/abs/1708.08907}{Full version} (numbering used here)}
}

@misc{hua26,
  author = {Yichen Huang},
  title  = {A {Bulow--Klemperer} Theorem for Bundling and Improved Approximation Bounds for Simple Auctions},
  year   = {2026},
  note   = {\href{https://arxiv.org/abs/2610.24973v2}{arXiv:2610.24973v2}}
}

@misc{lsd26,
  author = {Tingyi Lin and Yichen Shi and Ke Dong and Jiazhuo Li and Shawn Yu and Huanxi Zhang},
  title  = {The Exact Welfare Guarantee of Fixed-Price Bilateral Trade},
  year   = {2026},
  note   = {\href{https://arxiv.org/abs/2609.35888}{arXiv:2609.35888}}
}

@inproceedings{bgn17,
  author    = {Moshe Babaioff and Yannai A. Gonczarowski and Noam Nisan},
  title     = {The Menu-Size Complexity of Revenue Approximation},
  booktitle = {Proceedings of the 49th Annual ACM SIGACT Symposium on Theory of Computing (STOC)},
  pages     = {869--877},
  year      = {2017},
  note      = {\href{https://doi.org/10.1145/3055399.3055426}{Proceedings version}.
               \href{https://doi.org/10.1016/j.geb.2021.03.001}{Journal version}.
               \href{https://arxiv.org/pdf/1604.06580v4}{2021 full version} (numbering used here)}
}

@article{hn17,
  author  = {Sergiu Hart and Noam Nisan},
  title   = {Approximate Revenue Maximization with Multiple Items},
  journal = {Journal of Economic Theory},
  volume  = {172},
  pages   = {313--347},
  year    = {2017},
  note    = {\href{https://doi.org/10.1016/j.jet.2017.09.001}{Journal version}}
}

@article{hn19,
  author  = {Sergiu Hart and Noam Nisan},
  title   = {Selling Multiple Correlated Goods: Revenue Maximization and Menu-Size Complexity},
  journal = {Journal of Economic Theory},
  volume  = {183},
  pages   = {991--1029},
  year    = {2019},
  note    = {\href{https://doi.org/10.1016/j.jet.2019.07.006}{Journal version}}
}

@inproceedings{kms19,
  author    = {Pravesh Kothari and Divyarthi Mohan and Ariel Schvartzman and Sahil Singla and S. Matthew Weinberg},
  title     = {Approximation Schemes for a Unit-Demand Buyer with Independent Items via Symmetries},
  booktitle = {Proceedings of the 60th IEEE Annual Symposium on Foundations of Computer Science (FOCS)},
  pages     = {220--232},
  year      = {2019},
  note      = {\href{https://doi.org/10.1109/FOCS.2019.00023}{Proceedings version}.
               \href{https://arxiv.org/pdf/1905.05231v3}{Full version} (numbering used here)}
}

@inproceedings{dw12,
  author    = {Constantinos Daskalakis and S. Matthew Weinberg},
  title     = {Symmetries and Optimal Multi-Dimensional Mechanism Design},
  booktitle = {Proceedings of the 13th ACM Conference on Electronic Commerce (EC)},
  pages     = {370--387},
  year      = {2012},
  note      = {\href{https://doi.org/10.1145/2229012.2229042}{Proceedings version}.
               \href{https://arxiv.org/pdf/1112.4006}{Full version} (numbering used here)}
}

@inproceedings{cdw12,
  author    = {Yang Cai and Constantinos Daskalakis and S. Matthew Weinberg},
  title     = {Optimal Multi-Dimensional Mechanism Design: Reducing Revenue to Welfare Maximization},
  booktitle = {Proceedings of the 53rd IEEE Symposium on Foundations of Computer Science (FOCS)},
  pages     = {130--139},
  year      = {2012},
  note      = {\href{https://doi.org/10.1109/FOCS.2012.88}{Proceedings version}.
               \href{https://arxiv.org/pdf/1207.5518}{Full version} (numbering used here)}
}

@inproceedings{rub16,
  author    = {Aviad Rubinstein},
  title     = {On the Computational Complexity of Optimal Simple Mechanisms},
  booktitle = {Proceedings of the 7th Innovations in Theoretical Computer Science Conference (ITCS)},
  pages     = {21--28},
  year      = {2016},
  note      = {\href{https://doi.org/10.1145/2840728.2840736}{Proceedings version}.
               \href{https://arxiv.org/pdf/1511.04741}{Full version} (numbering used here)}
}

@inproceedings{cmpy18,
  author    = {Xi Chen and George Matikas and Dimitris Paparas and Mihalis Yannakakis},
  title     = {On the Complexity of Simple and Optimal Deterministic Mechanisms for an Additive Buyer},
  booktitle = {Proceedings of the 29th Annual ACM-SIAM Symposium on Discrete Algorithms (SODA)},
  pages     = {2036--2049},
  year      = {2018},
  note      = {\href{https://doi.org/10.1137/1.9781611975031.133}{Proceedings version}.
               \href{https://arxiv.org/pdf/1702.07032}{Full version} (numbering used here)}
}

@inproceedings{gw18,
  author    = {Yannai A. Gonczarowski and S. Matthew Weinberg},
  title     = {The Sample Complexity of Up-to-{$\varepsilon$} Multi-Dimensional Revenue Maximization},
  booktitle = {Proceedings of the 59th Annual IEEE Symposium on Foundations of Computer Science (FOCS)},
  pages     = {416--426},
  year      = {2018},
  note      = {\href{https://doi.org/10.1109/FOCS.2018.00047}{Proceedings version}.
               \href{https://arxiv.org/pdf/1808.02458}{Full version} (numbering used here)}
}

@inproceedings{rz21,
  author    = {Aviad Rubinstein and Junyao Zhao},
  title     = {The Randomized Communication Complexity of Randomized Auctions},
  booktitle = {Proceedings of the 53rd Annual ACM SIGACT Symposium on Theory of Computing (STOC)},
  pages     = {882--895},
  year      = {2021},
  note      = {\href{https://doi.org/10.1145/3406325.3451111}{Proceedings version}.
               \href{https://arxiv.org/pdf/2104.11275}{Full version} (numbering used here)}
}

@inproceedings{bdk23,
  author    = {Moshe Babaioff and Shahar Dobzinski and Ron Kupfer},
  title     = {Simplicity in Auctions Revisited: The Primitive Complexity},
  booktitle = {Proceedings of the 24th ACM Conference on Economics and Computation (EC)},
  pages     = {153--182},
  year      = {2023},
  note      = {\href{https://doi.org/10.1145/3580507.3597695}{Proceedings version}.
               \href{https://arxiv.org/pdf/2207.09853}{Full version} (numbering used here)}
}
\endgroup

\clearpage
\appendix
\numberwithin{equation}{section}
\section{Omitted Proofs}\label{app:proofs}

\subsection{Proof of Lemma~\ref{lem:coupling}}\label{app:coupling}

\begin{proof}
The location in~\eqref{eq:location} depends on the realized low
values. We split the values and group the items so that the
\emph{mean} low values predict the location of a high value, with
errors weighted by the probability of that value. We then allow
at most one high value per group and couple its location to the
one in~\eqref{eq:location}. To preserve both laws we redraw some
low values. We choose the thresholds last to meet~\eqref{eq:four}.

\proofstep{Splitting each value}
Fix \(0<\ell<h\le T\). We discard values in \((\ell,h]\) at expected cost
\[
 w=\sum_i\E[X_i\ind_{\{\ell<X_i\le h\}}].
\]
Write \(\pi_i=\Pr(X_i>h)\) and let \(P=D/h\). Since \(\sum_i\E X_i\le D\),
we have \(\sum_i\pi_i\le P\).
Fix a rounding tolerance \(\gamma>0\). We round values above \(h\) to
distinct grid points \(t_1,\ldots,t_J\in[h,T]\) with error at most
\(\gamma\), using \(J\le1+\ceil{T/\gamma}\). Let \(\pi_{ij}\) be the
unconditional probability that \(X_i>h\) and rounds to \(t_j\).

Let \(\Pr(H_i=t_j)=\pi_{ij}\), with the remaining mass at zero.
Independently of \(H_i\), draw \(U_i^0\) from the law of
\(X_i\ind_{\{X_i\le\ell\}}\) conditional on \(X_i\le h\), setting
\(U_i^0=0\) if \(\pi_i=1\). Use independent draws across items.
The discarded interval contributes mass at zero, so
\(H_i+U_i^0\ind_{\{H_i=0\}}\) has the law of the rounded and
truncated item. Rounding and truncating \(X\) coordinatewise
therefore gives a coupling at expected \(\ell_1\) distance at most
\(w+\gamma P\).

The simulation needs a low value even when the same item has a high
value. We also need a positive mean low value whenever \(\pi_i>0\).
For a shift parameter \(\alpha>0\) we set
\[
      U_i=U_i^0+\alpha\pi_i,\qquad d_i=\E U_i\ge\alpha\pi_i .
\]
Restoring \(U_i^0\) on \(H_i>0\) and adding the shift cost at most
\((\ell+\alpha)\pi_i\) in expectation. The original low parts had
expected sum at most \(D\). Thus for \(H=(H_i)_{i=1}^m\) and
\(\ell P,\alpha P\le1\),
\begin{equation}\label{eq:split}
 \E\norm{X-(U+H)}\le w+(\gamma+\ell+\alpha)P,\qquad
 \sum_i d_i\le D_0:=D+2 .
\end{equation}

\proofstep{Grouping the items}
We want small mean totals in groups with several items and a small
total error in the joint probabilities of high values and their
locations. Fix \(0<b\le\alpha/2\).
Each item with \(d_i>b/2\) forms a group of its own. For the other
items we take the ratios \(\pi_{ij}/d_i\) to be zero when \(d_i=0\),
since then \(\pi_i=0\). We partition the range of
\[
       \left(a_i,\frac{\pi_{i1}}{d_i},\ldots,\frac{\pi_{iJ}}{d_i}\right)
       \ \in\ [0,1]\times[0,1/\alpha]^J
\]
into \(F\) boxes of side length at most \(\nu\) in the first
coordinate and \(\zeta>0\) in the others, using a regular grid.
Within each box we close a group when its mean reaches \(b/2\).
Since the last item adds at most \(b/2\), the mean stays at most
\(b\). Apart from one possible unfinished group per box, every group
has mean at least \(b/2\), including the singletons set aside earlier.
By~\eqref{eq:split},
\[
 |\mathcal G|\le G:=\ceil{2D_0/b}+F .
\]
Let \(\pi_{gj}=\sum_{i\in g}\pi_{ij}\) and \(\pi_g=\sum_j\pi_{gj}\).
These are sums of marginal probabilities. We will use them as the
probabilities of mutually exclusive high values. This is possible
because \(\pi_g\le d(g)/\alpha\le b/\alpha\) in a group with several
items, and \(\pi_g\le1\) for a singleton.

If \(d(g)>0\), then \(\pi_{gj}/d(g)\) is the average of the ratios
\(\pi_{ij}/d_i\) with weights \(d_i/d(g)\). Each positive-weight
ratio is within \(\zeta\) of this average. For a singleton the
difference vanishes. Multiplying by \(d_i\) and summing gives
\begin{equation}\label{eq:ratios}
 \sum_{g:\,d(g)>0}\sum_j\sum_{i\in g}
 \left|\pi_{ij}-\pi_{gj}\frac{d_i}{d(g)}\right|
 \le J\zeta D_0 .
\end{equation}
Since \(U_i^0\in[0,\ell]\) and the shift is deterministic,
\(\Var(U_i)=\Var(U_i^0)\le\ell\E U_i^0\le\ell d_i\).
The low draws are independent across items. Applying \technique{Cauchy--Schwarz}
first to each group's deviation and then to the sum over groups gives
\begin{equation}\label{eq:concentration}
 \Delta\le\sum_g\sqrt{\ell d(g)}\le\sqrt{G\ell D_0}.
\end{equation}
The bound \(G\) is independent of \(\ell\). This is why we can require
concentration even after choosing \(b\) very small.

\proofstep{Allowing at most one high value per group}\label{step:collision}%
In each group we replace the high vector by one in which, with
probability \(\pi_{ij}\), only item \(i\) is high and has value \(t_j\).
With the remaining probability \(1-\pi_g\), all entries are zero.
We make these replacements independently across groups and independently
of \(U\). They preserve the marginal law of
every item but eliminate simultaneous high values in a group.

We match every realization with exactly one high item. For item
\(i\) at \(t_j\), independence gives mass
\(\pi_{ij}\prod_{i'\in g\setminus\{i\}}(1-\pi_{i'})\), at most
the available \(\pi_{ij}\). By the \technique{union bound}, the unmatched
high mass on the replacement side is at most
\[
 \sum_{i\in g}\pi_i\sum_{i'\in g\setminus\{i\}}\pi_{i'}
 \le \pi_g^2 .
\]
It contributes at most \(T\pi_g^2\) in expectation. The same bound
holds for the expected unmatched value on the original side, since
the total expectations agree and the matched values coincide.
We couple the remaining mass arbitrarily and bound the distance by
the sum of the two unmatched values. Singletons cost nothing.
Using \(\pi_g\le b/\alpha\) for the other groups and
\(\sum_g\pi_g\le P\), the total expected \(\ell_1\) distance is at most
\begin{equation}\label{eq:collision}
                   2T(b/\alpha)P .
\end{equation}

\proofstep{Changing the location}
Let \(Z_g\) be the high value in the replacement group, or zero.
Conditional on \(Z_g=t_j\) with \(\pi_{gj}>0\), the location
from Step~\ref{step:collision} has probabilities \(\pi_{ij}/\pi_{gj}\).
We call this the old location. Our target is the draw in~\eqref{eq:location}. Let \(\omega_i=\Pr(I_g=i\mid U)\), using the
convention at zero, and put \(\bar\omega_i=\E\omega_i\).
We first compare the old probabilities with these averages.

For \(d(g)>0\), the identity \(U_i=\omega_i U(g)\) holds even when
\(U(g)=0\). Hence
\[
 \sum_{i\in g}\left|\bar\omega_i-\frac{d_i}{d(g)}\right|
 =\frac{1}{d(g)}\sum_{i\in g}
       \left|\E\!\left[\omega_i\bigl(d(g)-U(g)\bigr)\right]\right|
 \le \frac{\E|U(g)-d(g)|}{d(g)},
\]
where the inequality uses \(\sum_{i\in g}\omega_i=1\).
When \(d(g)=0\), no high value needs to be placed.

Conditional on \(Z_g=t_j\), we use a \technique{maximal coupling}
of the old location law \((\pi_{ij}/\pi_{gj})_{i\in g}\) and the averaged law
\((\bar\omega_i)_{i\in g}\).
A mismatch costs at most \(2T\), and its probability is half the
\(\ell_1\) distance between these laws. Weighting by \(\pi_{gj}\)
cancels the denominator in the old probabilities. To compare with
the averaged probabilities, we first replace \(\pi_{ij}\) by
\(\pi_{gj}d_i/d(g)\), at the cost in~\eqref{eq:ratios}. The remaining
error in a group, summed over \(j\), is at most
\(\pi_g\E|U(g)-d(g)|/d(g)\). Since \(\pi_g\le d(g)/\alpha\),
the expected cost of all moves is bounded by
\begin{equation}\label{eq:move}
 T\sum_{g,j}\sum_{i\in g}|\pi_{ij}-\pi_{gj}\bar\omega_i|
       \le T\bigl(J\zeta D_0+\Delta/\alpha\bigr).
\end{equation}

\proofstep{Redrawing the low values}
The coupling of locations only fixes their joint probabilities.
On the old side the location must be independent of the low values.
On the new side it must follow~\eqref{eq:location} given those values.
If we kept the same low values on both sides, they could reveal
information about the old location through the new one. We therefore
sample the new side first and reconstruct the old side conditionally.

Fix a group \(g\). Write \(\mu_g\) for the law of its low vector
\(U|_g=(U_i)_{i\in g}\), and use hats for the old variables. Whatever
the value of \(Z_g\), draw \(U|_g\) from \(\mu_g\) and then \(I_g\)
by~\eqref{eq:location}, with the same convention at zero. When
\(Z_g=0\), keep \(\widehat U|_g=U|_g\). For a singleton keep the same
low value even when \(Z_g>0\), since there is only one possible location.

Suppose now that \(g\) has several items and \(Z_g=t_j\) with
\(\pi_{gj}>0\). Write \(\kappa^j_{ii'}\) for the probability of the
pair \((i,i')\) in the maximal coupling used in~\eqref{eq:move}.
The row sums are \(\pi_{ij}/\pi_{gj}\) and the column sums are
\(\bar\omega_{i'}\). Given \(I_g=i'\), draw \(\widehat I_g=i\) with
probability \(\kappa^j_{ii'}/\bar\omega_{i'}\). A column of mass zero
is never sampled. Draw \(\widehat U|_g\) independently from \(\mu_g\).
For every measurable set \(\mathcal S\) of low vectors,
\[
 \Pr\bigl(\widehat I_g=i,I_g=i',\widehat U|_g\in\mathcal S\mid Z_g=t_j\bigr)
       =\kappa^j_{ii'}\mu_g(\mathcal S).
\]
Summing over \(i'\) gives \((\pi_{ij}/\pi_{gj})\mu_g(\mathcal S)\),
as required for the old location and low vector to be independent
given the high value. On the new side the law of \((U|_g,I_g)\)
is the same for every \(Z_g\), because its sampling rule never uses
\(Z_g\). Independent draws across groups give \((U,I)\) independent
of \(Z\), with the indices conditionally independent given \(U\).

We redraw only when \(Z_g>0\) in a group with several items. Conditional
on this event, the expected distance between the low vectors is at most
the sum of their expected totals, \(2d(g)\). Since \(d(g)\le b\) in
these groups and \(\sum_g\pi_g\le P\), the redraws cost at most \(2bP\).
The old law recovered here is precisely the replacement law in
Step~\ref{step:collision}, with the low vector independent of the
high values and their locations. Gluing the couplings and adding
the redraw cost to~\eqref{eq:split}, \eqref{eq:collision}
and~\eqref{eq:move} by the \technique{triangle inequality} gives
\begin{equation}\label{eq:budget}
 e_0\le w+(\gamma+\ell+\alpha)P+
      2T(b/\alpha)P+TJ\zeta D_0+T\Delta/\alpha+2bP .
\end{equation}

\proofstep{Choosing the thresholds}
We need one finite list of possible parameter choices for every
distribution satisfying the hypotheses of the lemma. We first fix the
upper endpoint \(0<h\le T\) and bound all terms in~\eqref{eq:budget}
except the cost \(w\) of the discarded interval. With \(P=D/h\), take
\[
 \gamma=\alpha=\frac{\rho}{8P},\qquad
 K=\ceil{\frac{P}{\lambda}},\qquad
 \widehat J=1+\ceil{\frac{T}{\gamma}} .
\]
Since \(\E k(Z)\le P\), \technique{Markov's inequality} gives
\(\Pr(k(Z)>K)\le\lambda\). With \(J\le\widehat J\), take
\[
 \zeta=\frac{\rho}{8T\widehat J D_0},\qquad
 b=\min\left\{\frac{\alpha}{2},\frac{\rho}{K},
                         \frac{\rho\alpha}{16TP}\right\}.
\]
The choice of \(b\) gives \(Kb\le\rho\) and
\(2T(b/\alpha)P\le\rho/8\). Including the right endpoint in the
last interval along each grid axis gives \(G\le\widehat G\), where
\[
 \widehat G=\ceil{\frac{2D_0}{b}}+
          \ceil{\frac{1}{\nu}}\ceil{\frac{1}{\alpha\zeta}}^{\widehat J}.
\]
Since \(\widehat G\) depends only on the upper endpoint and the fixed
parameters, we can take
\[
 \ell(h)=\min\left\{\alpha,\,
             \frac{1}{\widehat G D_0}\left(\frac{\rho\alpha}{8T}\right)^2
          \right\}.
\]
Since \(D\ge1\), we have \(0<\ell(h)\le\alpha=\rho h/(8D)<h\).
In particular, \(\ell P,\alpha P\le1\), as required in~\eqref{eq:split}.
By~\eqref{eq:concentration}, \(\Delta\le\rho\alpha/(8T)\le\rho\).
In~\eqref{eq:budget} the rounding, restoration and shift together
cost at most \(3\rho/8\). Each of the last four terms is at most
\(\rho/8\), using \(\alpha<T\) for the redraw cost. Thus
\(e_0\le w+7\rho/8\).

We now find a gap with \(w\le\rho/8\). Starting at \(h_1=T\),
set \(h_{j+1}=\ell(h_j)\) for \(j=1,\ldots,\ceil{8D/\rho}\).
The disjoint intervals \((h_{j+1},h_j]\) contribute at most \(D\)
in total, so one has \(w\le\rho/8\). The maxima of
\(\widehat G,\widehat J,K\) over this finite list depend only on
\(T,D,\rho,\lambda,\nu\). For the chosen interval,
\(e_0\le w+7\rho/8\le\rho\).
\end{proof}

\subsection{Proof of Proposition~\ref{prop:bounded}}\label{app:payments}

\begin{proof}
We turn the averaged choices into a menu for the original buyer.
The second discount protects revenue even if this buyer chooses
a different option. Fix \(T,D,L,\xi,X,M\) as in the proposition.
To divide the loss among discounts, discarded lists and approximation
errors, take
\[
 \theta=\min\left\{\frac12,\frac{\xi}{6L}\right\},\qquad
 \lambda=\min\left\{\frac12,\frac{\xi}{3L}\right\},\qquad
 \rho=\min\left\{\frac12,\frac{\xi\theta}{36}\right\},\qquad
 \nu=\frac{\rho}{D}.
\]
Apply Lemma~\ref{lem:coupling} with \(\rho,\lambda,\nu\).
Discount the prices of \(M\) by a factor \(1-\theta\) to obtain
\(M_1\). Form \(q^s,\bar p^s\) as in Section~\ref{sec:lists} by
averaging the choice of \(Y(s)\) on \(M_1\). Retain the lists with
\(k(s)\le K\).

For each retained list \(s\), charge \((1-\theta)\bar p^s\) and give
every item in \(g\) probability
\[
       \bar q_g^s=\min\{q_g^s,\min_{i\in g}a_i\}.
\]
Call this menu, including the outside option, \(M'\). Since
\(x^s_{I_g}\le a_{I_g}\) and the limits within a group differ by at
most \(\nu\), the reduction in probability is at most \(\nu\).

\textit{A bound for all alternatives.}
We need one error estimate that holds for every option at once.
For any \(X,z\), the change from \(W(z)\cdot q^s\) to the gross value
\(\sum_g X(g)\bar q_g^s\) is at most
\[
       e(X,z)=\sum_g|X(g)-W_g(z)|+\nu\norm{X}.
\]
The simulated total in group \(g\) is \(U(g)+Z_g\), so the \technique{triangle
inequality} gives \(\E e(X,Z)\le e_0+\Delta+\nu D\).

On \(A=\{k(Z)\le K\}\) we can use the option for \(Z\) as the
reference in~\eqref{eq:discount}. By~\eqref{eq:incentive}, before
the second discount its utility at \(W(Z)\) is within \(2(\Delta+Kb)\)
of the maximum, even when the outside option is available. The change in gross value is at
most \(e(X,Z)\) for every option at once, so
\[
 p_{M'}(X)\ge (1-\theta)\bar p^Z
                 -\frac{2}{\theta}\bigl(\Delta+Kb+e(X,Z)\bigr)
                 \qquad\text{on } A .
\]

The reference price \(\bar p^Z\) need not equal the price paid by
\(Y\) on this draw. To average the inequality, we condition on the
list alone. Since \(Z\) is independent of \((U,I)\),
\(\bar p^Z=\E[p_{M_1}(Y)\mid Z]\). Conditioning also on \(X\) could
change this expectation, since \(X\) and \(Y\) are coupled.
The event \(A\) depends only on \(Z\), and payments on \(A^c\)
are nonnegative. Hence
\[
 \Rev_X(M')\ge (1-\theta)
       \bigl(\Rev_Y(M_1)-\E[\bar p^Z\ind_{A^c}]\bigr)
       -\frac{2}{\theta}\E[\ind_A(\Delta+Kb+e(X,Z))].
\]
The discarded lists cost at most \(L\lambda\) because \(\bar p^Z\le L\)
and \(\Pr(A^c)\le\lambda\). Substituting~\eqref{eq:firstdiscount} and
\(\E e(X,Z)\le e_0+\Delta+\nu D\), and using \(\Rev_X(M)\le L\) for
the two discounts, gives
\begin{equation}\label{eq:compression}
 \Rev_X(M')\ge\Rev_X(M)-2\theta L-L\lambda
       -\frac{4e_0+4\Delta+2Kb+2\nu D}{\theta}.
\end{equation}
By~\eqref{eq:four} and our choices of \(\theta,\lambda,\rho,\nu\),
the three losses are at most \(\xi/3\) each. All prices are at most
\(L\), and \(\Rev_X(M')\ge\Rev_X(M)-\xi\).

\textit{Counting the options.}
We use the finite list of thresholds \(h_j\) from
Appendix~\ref{app:coupling}. For a list with \(k\) positive entries,
we choose their groups and then their values. At \(h_j\), there are
at most \(\widehat G\) groups and at most \(\widehat J\) possible
positive values per group. Both counts, as well as \(K\), can depend
on \(h_j\). A common bound on the menu size is
\[
 \mathcal B(T,D,L,\xi)=
 \max_{1\le j\le\ceil{8D/\rho}}
 \left(1+\sum_{k=0}^{\min\{K,\widehat G\}}
                \binom{\widehat G}{k}\widehat J^{\,k}\right),
\]
where we evaluate \(K,\widehat G,\widehat J\) at \(h_j\) inside the
maximum. The first term counts the outside option separately because
the all-zero list may give a different option. The term for \(k=1\)
alone bounds the number of groups.
\end{proof}

\subsection{Proof of the Revenue Guarantees in Theorem~\ref{thm:sharp}}\label{app:size}

\begin{proof}
We prove~\eqref{eq:guarantee} for every subset of offers by finding
disjoint events, one per single-item offer, on which the corresponding
offer wins even when all others are available. We work in the units of
Section~\ref{sec:tail}, where optimal revenue is one. Fix
\(0<\eta<1\) and set \(\tau=\eta/10\). By Section~\ref{sec:model}
we can choose a finite menu \(M\) earning at least \(1-\tau\).

\proofstep{Choosing the cutoffs}
We seek a price interval that contributes little revenue.
Start with \(L_1=1\). For \(j=1,\ldots,\ceil{1/\tau}\), write \(L=L_j\).
We take \(T=T_j\) to be the first number in \(2,4,8,\ldots\)
satisfying the first three inequalities below and choose \(L'=L_{j+1}\)
to make the fourth tight.
\begin{equation}\label{eq:scales}
 \frac{L+D_T+1/2}{T}\le\tau,\qquad
 \frac{2D_T}{\tau^2 T}\le\tau,\qquad
 (1-\tau)\tau T>L,\qquad
 \frac{D_T^2+TD_T}{L'}\le\tau .
\end{equation}
Such a \(T\) exists since \(D_T=6+\log T=o(T)\), and
\(L'=(D_T^2+TD_T)/\tau>T>L\). The list depends only on \(\eta\).
The price intervals \((L_j,L_{j+1}]\) are disjoint and total revenue is
at most one. Fix a triple from the list for which
\[
       \E\bigl[p_M(V)\ind_{\{L<p_M(V)\le L'\}}\bigr]\le\tau .
\]

\proofstep{Bounding the two revenue contributions}
Let \(E=\{V_{\max}<T\}\) and let \(X\) have the conditional law of
\(V\) given \(E\). The coordinates remain independent since \(E\)
is an intersection of events, one for each coordinate. By
Lemma~\ref{lem:moments}, \(\Pr(E)\ge1/2\) and
\(\sum_i\E X_i\le 2D_T\).

Let \(M_0\) contain the options of \(M\) priced at most \(L\), and
define \(a_i\) from \(M_0\) as in Section~\ref{sec:tail}.
A buyer whose original choice remains available still pays the same
price. On \(E\) every payment is bounded by \(S_T\), since the outside
option guarantees zero utility. The contribution on \(E\) from prices above \(L'\) is thus
at most \(\E S_T^2/L'\le\tau\). Including the discarded price interval
gives
\[
       \E[p_M(V)\ind_E]\le\Pr(E)\Rev_X(M_0)+2\tau .
\]
Write \(c_i=1-a_i\) for the remaining probability of delivering
item \(i\) and let \(R_{\rm tail}=\sum_i c_i R_i(T)\le1\).
Applying Lemma~\ref{lem:tail} on the complement of \(E\) gives
\begin{equation}\label{eq:targets}
    1-\tau\le\Rev_V(M)
       \le \Pr(E)\Rev_X(M_0)+R_{\rm tail}+3\tau .
\end{equation}

\proofstep{Constructing the menu}\label{step:offers}%
We apply Proposition~\ref{prop:bounded} to \(X,M_0\) with \(D=2D_T\)
and \(\xi=\tau\). For each allocation we keep only the lowest price,
since every type strictly prefers it to any higher price for that
allocation. We then multiply prices and delivery probabilities by
\(1-\tau\). This preserves the partition and all choices, including
ties, because utilities and payments scale together. The resulting
group menu \(M'\) contains the outside option, respects every \(a_i\), and has
prices at most \(L\). Since all delivery probabilities are strictly
below one, no option in \(M'\) is a deterministic single-item offer.
Moreover,
\[
   \Rev_X(M')\ge (1-\tau)\bigl(\Rev_X(M_0)-\tau\bigr).
\]

For each \(i\) with \(c_i\ge\tau\) and \(R_i(T)>0\), choose a finite
\(r_i\ge T\) with
\[
       r_i\Pr(V_i\ge r_i)\ge(1-\tau)R_i(T).
\]
Such a price exists by the definition of the supremum. We offer
item \(i\) alone with certainty at \(p_i=(1-\tau)c_i r_i>L\)
by~\eqref{eq:scales}. Let \(I\) index these offers. For every
\(S\subseteq I\), let
\(M_S\) consist of \(M'\) and the offers in \(S\). On \(E\) a switch
from \(M'\) to any added offer increases payment.

For \(i\in I\) we identify an event on which its offer strictly
beats every alternative in the full menu \(M_I\). Set
\begin{equation}\label{eq:offer-events}
        E_i=\left\{V_i\ge r_i,\quad
                      \sum_{j\ne i}V_j\le\tau^2T/2\right\}.
\end{equation}
These events lie outside \(E\) since \(r_i\ge T\). They are pairwise
disjoint since on \(E_i\) every other value is strictly below \(T\).
On \(E_i\), every option of \(M'\) gives utility at most
\(a_i V_i+\sum_{j\ne i}V_j\). The advantage of the new offer for \(i\)
over any such option is at least
\[
       c_i V_i-p_i-\sum_{j\ne i}V_j
          \ge \tau c_i r_i-\tau^2T/2
          \ge \tau^2T/2>0 .
\]
The offer for \(i\) also beats every other new offer. Its utility is at
least \(\tau c_i r_i\), whereas each other offer has gross value at
most \(\tau^2T/2\). Thus the buyer pays \(p_i\) on \(E_i\).

We cannot apply Markov's inequality directly to the other values, which
may have infinite means. Since \(\tau^2T/2<T\), truncating each of them
at \(T\) leaves the event defining their sum in \(E_i\) unchanged.
\technique{Markov's inequality} for the truncated sum, Lemma~\ref{lem:moments}
and~\eqref{eq:scales} bound the probability of exceeding
\(\tau^2T/2\) by \(\tau\). Independence gives
\(\Pr(E_i)\ge(1-\tau)\Pr(V_i\ge r_i)\).

\proofstep{Establishing the revenue guarantees}
Each item has at most one deterministic single-item offer.
By Appendix~\ref{app:payments}, any \(C_\eta\) at least
\(\max_j\mathcal B(T_j,2D_{T_j},L_j,\tau)\) bounds both the number
of groups and the size of \(M'\), including the outside option.

In normalized units set
\begin{equation}\label{eq:core-guarantees}
 \phi_0=\Pr(E)\Rev_X(M'),\qquad
 \phi_i=(1-\tau)^3 c_i R_i(T)\quad(i\in I).
\end{equation}
The three factors of \(1-\tau\) in \(\phi_i\) come from the choice of
\(r_i\), the price discount and the probability bound for the other
items. Whenever \(i\in S\), its offer still wins on \(E_i\).
Disjointness of \(E\) and the \(E_i\)'s gives the first inequality
in~\eqref{eq:guarantee} for every \(S\).

The omitted items contribute at most \(\tau\) to \(R_{\rm tail}\)
since \(\sum_i R_i(T)\le1\). Thus the sum of the \(\phi_i\)'s is at
least \(R_{\rm tail}-4\tau\). By~\eqref{eq:targets} and the bound on \(\Rev_X(M')\),
\[
 \phi_0+\sum_{i\in I}\phi_i
 \ge (1-\tau)\bigl(\Pr(E)\Rev_X(M_0)+R_{\rm tail}-5\tau\bigr)
 \ge (1-\tau)(1-9\tau)\ge 1-\eta .
\]
Rescaling prices and guarantees by \(R\) gives~\eqref{eq:guarantee}.
\end{proof}

\subsection{Proof of Theorem~\ref{thm:algorithm}}\label{app:algorithm}

\begin{algorithm}[H]
\caption{Computing the menu from the marginal lists}\label{alg:menu}
\small
\begin{algorithmic}[1]
\State Let \(s\) be the sum of single-item revenues. If \(s=0\), return only the outside option.
\While{\(\sum_i\E\min\{V_i,s\}>6s\)}
    \State \(s\gets 2s\)
\EndWhile
\State Set \(\widetilde V_i=V_i/s\) and \(t=1/(20\ceil{1/\eta})\).
\For{each triple \((L,T,L')\) from~\eqref{eq:scales} with \(t\) for \(\tau\) and \(d_T=6+\log_2 T\) for \(D_T\)}
    \State Compute the conditional marginals below \(T\) and the best prices at or above \(T\).
    \State Split each conditional atom on the grid~\eqref{alg:grid} preserving its mean.
    \State At each leaf of a balanced tree of items, keep all \(G=\mathcal B(T,2d_T,L,t)\) group choices.
    \For{each internal node, from the leaves up}
        \State Merge every pair of child records by truncated convolution and addition.
        \State Keep one record per cell of~\eqref{alg:mesh} with child pointers, or one if the weight is zero.
    \EndFor
    \State Solve~\eqref{alg:program} for each root record.
\EndFor
\State Recover the assignment and menu with the highest objective across all triples.
\State Discount prices as in~\eqref{alg:transfer} and keep the cheapest row for each allocation.
\State Multiply group prices and delivery probabilities by \(1-t\).
\State Form the eligible single-item offers and compute their guarantees~\eqref{alg:offers}.
\State Keep the \(\ceil{(1-\varepsilon)m/(1-\eta)}\) offers with largest guarantees, or all if fewer.
\State \Return the group menu and retained offers with prices multiplied by \(s\).
\end{algorithmic}
\end{algorithm}

\begin{proof}
When can we discard a partial assignment before we know where
the remaining items will go? We compare the laws of the rounded group
totals and the revenue available at high prices. The error in this
comparison grows at most additively when we merge assignments. This
lets us optimize~\eqref{eq:score} over a short list at the root
and recover a menu on the original items.

\proofstep{Choosing units and cutoffs}
To set the scale without computing \(R\), we compute the sum \(s\)
of the optimal single-item revenues from the marginal lists.
If \(s=0\), every value vanishes almost surely and we return the
outside option. Otherwise, we double \(s\) until
\[
             \sum_i \E\min\{V_i,s\}\le 6s .
\]
The initial sum is at most \(R\) by separate sales. Every \(s\ge R\)
passes the test by Lemma~\ref{lem:moments} at \(T=1\), since each
\(\min\{V_i/s,1\}\) is nonincreasing in \(s\). Hence \(s\le 2R\).
Write \(\widetilde V_i=V_i/s\) and \(r_*=R/s\ge1/2\). We work in these units
until posting the menu.

Lemmas~\ref{lem:moments} and~\ref{lem:tail} apply to \(\widetilde V\) even
if \(r_*>1\). Their proofs use the normalization only for
\eqref{eq:separate}, which follows from the initial scale, and the
bound on the expected sum truncated at one, which follows from the
stopping test. For powers of two \(T\ge2\), we use the integer
\(d_T=6+\log_2 T\ge D_T\) in all these bounds.

To compute all cutoffs from one integer precision parameter, we set
\[
         t=\frac{1}{20\ceil{1/\eta}}\le\frac{\eta}{20}.
\]
We construct the \(\ceil{1/t}\) intervals \((L,L']\) as in
Appendix~\ref{app:size}, replacing \(\tau,D_T\) by \(t,d_T\)
in~\eqref{eq:scales}. For each interval, put
\[
 E=\{\max_i\widetilde V_i<T\},\qquad \pi=\Pr(E),\qquad
 X\sim(\widetilde V\mid E),\qquad w_i=\max_{z\ge T} z\Pr(\widetilde V_i\ge z).
\]
By independence, we compute \(\pi\) and the conditional marginals
separately. If \(w_i>0\), we take a maximizing price \(z_i\) among
the support points of \(\widetilde V_i\) at least \(T\). We include the atom
at the price. By~\eqref{eq:moments} and~\eqref{eq:separate},
\[
      \pi\ge1/2,\qquad \sum_i\E X_i\le D:=2d_T,\qquad
      \sum_i w_i\le1 .
\]

\proofstep{Bounding the optimal score}
We allow \(G=\mathcal B(T,D,L,t)\) groups, some possibly empty.
We can compute \(G\) without knowing an optimal menu, since
Appendices~\ref{app:coupling} and~\ref{app:payments} give it
using only rational arithmetic, integer powers and ceilings.

For an assignment \(\ell\) of items to groups let
\[
           \bar X_j=\sum_{i:\ell(i)=j} X_i,\qquad
           b_j=\sum_{i:\ell(i)=j} w_i\qquad(1\le j\le G).
\]
We optimize~\eqref{eq:score} over the intervals, assignments,
delivery limits \(u_j\in[0,1]\), and finite menus \(A\) on the
group totals \(\bar X\). Each option of \(A\) costs at most \(L\)
and delivers each item of group \(j\) with a common probability
at most \(u_j\).

To bound this objective, take any finite menu \(M\) earning \(r_M\)
in the scaled units. One of the disjoint price intervals collects
at most \(tr_M\). In the proof of~\eqref{eq:targets} this replaces
the bound on revenue in the discarded interval. Payments above \(L'\)
on \(E\) still cost at most \(t\), as does the error in~\eqref{eq:tail}
on \(E^c\). Thus the menu \(M_0\) of prices at most \(L\), with
item limits \(a_i\) as in Section~\ref{sec:tail}, satisfies
\[
            \pi\Rev_X(M_0)+\sum_i(1-a_i)w_i\ge(1-t)r_M-2t .
\]
Apply Proposition~\ref{prop:bounded} to \(M_0\) with loss \(t\).
The resulting menu uses at most \(G\) groups. Taking \(u_j\) equal
to the largest delivery probability in each nonempty group gives
\(u_{\ell(i)}\le a_i\), so the second term cannot decrease. Since
finite menus approach \(r_*\) by Section~\ref{sec:model}, we obtain
\begin{equation}\label{alg:comparison}
     \sup_{L,\ell,u,A}
       \left(\pi\Rev_{\bar X}(A)+\sum_j(1-u_j)b_j\right)
           \ge (1-t)r_*-3t .
\end{equation}

\proofstep{Rounding the group totals}
We use \technique{mean-preserving rounding} and choose the mesh
so that transferring a menu in either direction between the actual
totals and the grid costs at most \(t\). Let
\begin{equation}\label{alg:grid}
 \theta=\frac{t}{2L},\qquad \omega=\frac{t\theta}{4},\qquad
 \delta=\frac{\omega^2}{4GD},\qquad
 K=\ceil{\frac{2(D^2+TD+\delta D)}{\omega\delta}} .
\end{equation}
For \(a\le X_i\le a+\delta\) between successive grid points, round
to \(a+\delta\) with probability \((X_i-a)/\delta\) and to \(a\)
otherwise. The rounded value \(\widehat X_i\) has conditional mean
\(X_i\). We round independently across items. The algorithm computes
these laws by splitting each atom. For a fixed assignment put
\[
    Z_j=\min\left\{K\delta,\sum_{i:\ell(i)=j}\widehat X_i\right\},
    \qquad W=\sum_i\widehat X_i .
\]
The conditional variance of a rounding error is the product of the
distances to the neighboring points, at most \(\delta X_i\).
The group errors before truncation therefore have total second moment
at most \(\delta D\). Also \(\E W^2\le D^2+TD+\delta D\) by independence
and \(X_i^2\le TX_i\). Truncation costs at most \(W\) and only when
\(W>K\delta\). By \technique{Cauchy--Schwarz},
\[
     \E\norm{\bar X-Z}\le \sqrt{G\delta D}+\frac{\E W^2}{K\delta}\le\omega .
\]
This holds for every assignment. The change in gross value of every
option is at most \(\norm{\bar X-Z}\). Multiplying prices by \(1-\theta\)
when transferring a menu, we lose at most
\begin{equation}\label{alg:transfer}
             \theta L+2\omega/\theta=t
\end{equation}
in expected payment by~\eqref{eq:discount}, with the original
maximizer as reference. The limits \(u_j\) stay fixed.

\proofstep{Merging and pruning assignments}
For a partial assignment we store a record \((\mu,b)\). In group
\(j\), \(\mu_j\) is the law of the truncated grid total \(Z_j\)
and \(b_j\) is the sum of the \(w_i\), using just the items assigned
so far. Empty groups have total zero.

Two records on disjoint sets of items determine the record of their
union. We add the sums and convolve the laws in each group, sending
indices \(k,k'\) to \(\min\{k+k',K\}\). Independence gives the
convolution. Nonnegativity lets us truncate after each addition.

For two records we use the distance
\[
   \mathcal D((\mu,b),(\mu',b'))=
     L\sum_j\operatorname{TV}(\mu_j,\mu'_j)+\sum_j |b_j-b'_j| ,
     \qquad \operatorname{TV}(P,Q)=\tfrac12\norm{P-Q}.
\]
Changing both inputs to a merge changes its output by at most the
sum of the two input distances. We use an independent
\technique{maximal coupling} for each pair of laws. Different sums require
a mismatch in at least one pair. At the root, the same \technique{union bound}
over groups compares the product laws of \(Z\). Since prices lie
in \([0,L]\) and \(1-u_j\in[0,1]\), the distance bounds the change
in the score on the grid for every fixed menu and every choice of
limits.

To prune the search, we place the items at the leaves of a
complete binary tree, padding
with zero items to the next power of two. At each leaf we keep all
\(G\) assignments. At an internal node \(v\) we merge every pair of
retained child records. We put the resulting records in cells and
keep the first record in each occupied cell, with pointers to its
two children. Its probabilities and tail sums stay exact.

The grid at \(v\) depends on the items below it through the weight
\[
  W_v=\sum_{i\text{ below }v}
       \bigl(L\Pr(\widehat X_i>0)+w_i\bigr),\qquad
  W_* = W_{\rm root}\le LD/\delta+1 .
\]
The last bound uses \(\widehat X_i\ge\delta\) when positive.
By the \technique{union bound}, all \(d=G(K+1)\) coordinates of
\[
       \bigl(L\mu_j(\delta),\ldots,L\mu_j(K\delta), b_j\bigr)_{j=1}^G
\]
lie in \([0,W_v]\).
We exclude the atom at zero because its probability can be close to
one even at a node of tiny weight. The other atoms determine it,
and total variation is at most the sum of the absolute differences
on the positive atoms.

At a node of weight zero we keep just one record. At every other
internal node \(v\) of height \(h\ge1\) above the leaves, we use
cells of side length \(\lambda_v\). We reserve half the error for
the root to keep the number of linear programs bounded. We set
\begin{equation}\label{alg:mesh}
       \lambda_v=
       \begin{cases}
          t/(2d), & v\text{ is the root},\\
          tW_v/(2dW_*h(h+1)), & \text{otherwise}.
       \end{cases}
\end{equation}
To index a cell, we divide each coordinate by \(\lambda_v\) and
round down to an integer. Replacing a record by another in its cell costs at
most \(d\lambda_v\) in \(\mathcal D\). Take any assignment at the leaves and follow its
representatives up the tree. By the merge bound, the error at a
node is at most the errors of its two children plus this replacement
cost. Since the weights at each height sum to \(W_*\), the error
at the root for \(W_*>0\) is at most
\begin{equation}\label{alg:pruning}
   \frac t2+\sum_{h\ge1}\frac{t}{2W_*h(h+1)}
                        \sum_{v:\,\mathrm{height}(v)=h} W_v
          \le t .
\end{equation}
For \(W_*=0\) or a tree with one leaf the error is zero.

\proofstep{Optimizing at the root}
For each retained root record put \(\mathcal Z=\{0,\delta,\ldots,K\delta\}^G\)
and let \(P_Z\) be the product of the group laws in the record.
We choose the limits \(u_j\), allocation vectors \(x_z\), and prices
\(p_z\) by solving the \technique{linear program}
\begin{equation}\label{alg:program}
\begin{aligned}
 \max\quad &\pi\sum_{z\in\mathcal Z}P_Z(z)p_z+\sum_{j=1}^G(1-u_j)b_j\\
 \text{subject to}\quad
   &z\cdot x_z-p_z\ge0 &&(z\in\mathcal Z),\\
   &z\cdot x_z-p_z\ge z\cdot x_{z'}-p_{z'}
                          &&(z,z'\in\mathcal Z),\\
   &0\le x_{zj}\le u_j\le1,\quad 0\le p_z\le L
                          &&(z\in\mathcal Z,\ 1\le j\le G).
\end{aligned}
\end{equation}
Any group menu obeying the limits induces feasible choices on the
entire grid, including reports of probability zero. Conversely, if we
post the rows of a feasible solution and include the outside option, the tie rule
gives at least the assigned payments. Thus the program optimizes the
score on the grid. The feasible set is the same for all records of
this interval, so the score comparison applies to its optimum as well.

We take the largest objective over the root records of all intervals
and recover the assignment by following its pointers. Write
\(P_0=\pi\sum_z P_Z(z)p_z\) for its first term. Starting from~\eqref{alg:comparison},
transfer to the grid and pruning each cost at most \(t\)
by~\eqref{alg:transfer} and~\eqref{alg:pruning}, respectively. Thus
\begin{equation}\label{alg:objective}
        P_0+\sum_j(1-u_j)b_j\ge (1-t)r_*-5t .
\end{equation}

\proofstep{Recovering the menu}
We discount the grid prices by \(1-\theta\) and assign each item
the delivery probability of its group. By~\eqref{alg:transfer} in
the reverse direction, this menu earns at least \(P_0-t\) on \(E\),
including the probability of \(E\). As in Step~\ref{step:offers}
of Appendix~\ref{app:size}, we keep the lowest price for each
allocation on the actual items and multiply prices and allocations
by \(1-t\). Every delivery probability is now strictly below one.

Set \(c_i=1-u_{\ell(i)}\). For each \(i\) in
\(I=\{i:c_i\ge t,\ w_i>0\}\), offer item \(i\) alone with certainty
at price \((1-t)c_i z_i>L\). We use the events in~\eqref{eq:offer-events}
with \(\widetilde V,t,z_i\) in place of \(V,\tau,r_i\).
The offer for \(i\) still wins on \(E_i\) because the group menu
respects the limits \(u_{\ell(i)}\). Equations~\eqref{eq:moments}
and~\eqref{eq:scales} give the same probability bound for the other
values. Here \(z_i\) attains the maximum for \(w_i\), so the choice
of price costs no additional factor. The guarantees in~\eqref{eq:guarantee}
hold in scaled units with
\begin{equation}\label{alg:offers}
         \phi_0=(1-t)\max\{0,P_0-t\},\qquad
         \phi_i=(1-t)^2c_iw_i\quad(i\in I).
\end{equation}
Omissions cost at most \(t\) in the second term of~\eqref{alg:objective}
since \(\sum_i w_i\le1\). The two factors of \(1-t\) cost at most
another \(2t\) there. Using \(r_*\ge1/2\) and \(20t\le\eta\) gives
\[
    \phi_0+\sum_{i\in I}\phi_i\ge(1-t)\bigl((1-t)r_*-9t\bigr)
                       \ge(1-\eta)r_* .
\]
We retain the offers specified by~\eqref{eq:retain} using these
computable guarantees, and multiply the prices by \(s\).
The other options, including the outside option, number at most \(1+(K+1)^G\).
This also bounds the number of groups. We enlarge \(C_\eta\)
if necessary to cover the maximum of this quantity over the list
of intervals.

\par\smallskip\noindent\textit{Bit complexity.}\enspace
We sum the work over all heights. Set \(W^+=LD/\delta+1\).
For \(W_v>0\), each coordinate has at most
\(1+\lfloor W_v/\lambda_v\rfloor\) cell indices. The weight cancels
at every nonroot node by~\eqref{alg:mesh}. With \(A_0=G\), the
number of retained records at height \(h\ge1\) is at most
\[
          A_h=\left(1+\left\lfloor
                      2dW^+h(h+1)/t\right\rfloor\right)^d .
\]
At an internal root we can replace \(h(h+1)\) by one. Thus both
the number of programs and their dimensions are bounded in terms
of the precision alone. There are fewer than \(2m/2^h\) nodes at height \(h\).
Even scanning the list of cells for every pair of child records
takes at most
\[
           2m\sum_{h\ge1}2^{-h}A_{h-1}^2(1+A_h)
\]
merges and comparisons. For fixed precision the summand is bounded
by a polynomial in \(h\) times \(2^{-h}\). Differentiating the geometric
series gives a computable bound on the sum.

The initial scale has polynomial bit length in \(B\), and \(R\)
is at most the sum of the maximum item values. Hence only polynomially
many doublings are needed. Computing the conditional laws and splitting
atoms uses sums and products of input rationals and the grid parameters.
To store each rounded law, we take the product of the denominators
of its masses as a common denominator. At a node the product of
these denominators over its leaves suffices for every entry in every
retained law, since convolutions combine disjoint sets of items.
Bit lengths therefore add over leaves. The same argument applies to
the tail sums and the products of group probabilities at the root.
Computing the cell indices requires just rational arithmetic and
integer division.

Thus the bit lengths are bounded by a computable function of
\(\ceil{1/\eta}\) times a polynomial in \(B\) of absolute degree.
The programs in~\eqref{alg:program} are bounded and allow the zero
solution. Polynomial-time \technique{rational linear programming} gives exact
optimal solutions. Recovering the assignment and sorting the guarantees
also take polynomial time in their encoding lengths. The total bit
cost is \(f(1/\eta)B^{O(1)}\).
\end{proof}

\phantomsection\label{app:growth}
\paragraph{Dependence on the loss.}
Both \(C_\eta\) and \(f(1/\eta)\) can be bounded by a tower of twos
of height \((1/\eta)^{O(1/\eta)}\) as \(\eta\downarrow0\). The
height comes from choosing the successive gaps between low and high
values in Appendix~\ref{app:coupling}.

Put \(q=20\ceil{1/\eta}\). Both constructions use at most \(q\)
price intervals, with precision \(\xi=\tau\) or \(t\) in
\([1/q,1/10]\). We claim \(L_j\le q^{12(j-1)}\) throughout the list.
Start with \(L_1=1\). Given the bound at \(j\le q\), the first power
of two \(T\ge q^7L_j\) has \(6+\log_2 T\le 7+12q\log_2 q\le q^3\).
It satisfies the first three conditions of~\eqref{eq:scales}
at either precision, so \(T_j<2q^7L_j\). The second condition
bounds the logarithmic term \(D_{T_j}\) or \(d_{T_j}\) by \(T_j\).
The last condition, taken at equality, gives
\(L_{j+1}\le2q^4T_j\le q^{12j}\).

For each interval, \(D\le2q^3\) and
\(\rho=\xi^2/(216L)\) in Appendix~\ref{app:payments}.
Thus \(T,D,L,1/\rho,1/\lambda,1/\nu\) and the number
\(\ceil{8D/\rho}\) of gaps are bounded by a common \(Q=q^{O(q)}\).
At an upper endpoint \(h\) put \(x=\max\{Q,1/h\}\).
In Step~6 of Appendix~\ref{app:coupling},
\(P,K,\widehat J,1/\alpha,1/\zeta,1/b\) are polynomially bounded
in \(x\). Hence \(\widehat G\) and \(1/\ell(h)\) are at most
\(2^{x^{O(1)}}\). The same bound holds for the list count at \(h\)
in Appendix~\ref{app:payments}, since every list has at most \(K\)
nonzero entries. Since every fixed power of \(x\) is at most \(2^x\)
for large \(x\), each update \(h\gets\ell(h)\) adds at most two
levels to the tower. The recursion restarts at \(T\) for each
price interval, so \(O(Q)\) levels suffice for \(\mathcal B\).

\Needspace{11\baselineskip}
For the algorithm, include the bit length of \(h\) in the maximum
defining \(x\). The cutoffs use rational arithmetic since \(T_j\)
is a power of two and we use \(d_{T_j}\). At each gap the same bound
\(2^{x^{O(1)}}\) covers the bit cost and the length of the next
endpoint. The power in \(\widehat G\) has exponent \(\widehat J\),
and each binomial coefficient in the list count uses at most \(K\)
factors.
With \(G=\mathcal B(T,D,L,t)\), the grid parameters \(K,1/\delta\)
in~\eqref{alg:grid}, the dimension \(d\) and \(W^+\) are polynomially
bounded in \(QG\). Thus \(2^{(QG)^{O(1)}}\) bounds the size of the
group menu and the number and dimensions of the programs per interval.
It also bounds the series in the bit complexity estimate. Indeed,
\(A_{h-1}^2(1+A_h)\le (QG)^{O(d)}h^{6d}\) for \(h\ge1\), and
\(\sum_{h\ge1}2^{-h}h^{6d}\le 2^{6d+1}(6d)!\)
by the \technique{binomial series}. The polynomial bit costs for
arithmetic and linear programming therefore add only a constant
number of levels.

\section{Lower Bounds from Binary Values}\label{app:binary}

Both~\eqref{eq:overhead} and~\eqref{eq:vanishing} follow from the
loss at which a single bundle price starts to suffice for binary values.
Fix \(0<p<1\). Each item is worth one with probability \(p\) and zero
otherwise, independently. Separate sales earn the full expected value
\(mp\). Let \(M_p(m,\varepsilon)\) be the minimum menu size for this
distribution at relative loss \(\varepsilon\), including the outside option. We write
\[
    \sigma_m=\sqrt{\frac{1-p}{p}\frac{\ln m}{m}}\qquad(m\ge2).
\]

To count options, we measure how much the buyer's choice reveals about
one item. Suppose a signal always reports one when the item is valuable
and reports one with probability \(a\) otherwise. With natural logarithms,
the mutual information between the value and the signal is
\[
    J_p(a)=H\bigl(p+(1-p)a\bigr)-(1-p)H(a),
    \qquad H(t)=-t\ln t-(1-t)\ln(1-t),
\]
where \(0\ln 0=0\). The function \(J_p\) decreases strictly to zero
on \([0,1]\) since \(H'\) is strictly decreasing on \((0,1)\).

\begin{lemma}[Binary values]\label{lem:binary}
For fixed \(0<p<1\), let \(0<\varepsilon_m<1\) satisfy
\(\limsup_{m\to\infty}\varepsilon_m/\sigma_m\le a\) for some
\(0\le a<1\). Then
\begin{equation}\label{bin:rate}
    \liminf_{m\to\infty}\frac{\ln M_p(m,\varepsilon_m)}{m}
      \ge J_p(a)>0.
\end{equation}
For each fixed \(a>1\), a single bundle price and the outside option suffice at
loss \(a\sigma_m\) for all sufficiently large \(m\).
\end{lemma}

\begin{proof}
We consider a buyer who values slightly fewer items. The seller must
still deliver almost all the items this buyer values. If the chosen
option also delivers too many of the other items, a buyer who values
more items can imitate this choice and earn too much utility.

\textit{Missed items.}
Let \(P\) be the product distribution with parameter \(p\). Fix a finite
menu \(M\) earning at least \((1-\varepsilon_m)mp\) under \(P\).
For type \(v\), write \(x(v)\) for the chosen allocation and \(u(v)\)
for utility. The expected value lost to nondelivery at \(v\) is
\(A(v)=\sum_i v_i(1-x_i(v))\). Since the rest of the value goes to
utility and payment,
\begin{equation}\label{bin:loss}
    \E_P A+\E_P u\le mp\varepsilon_m,\qquad A,u\ge0.
\end{equation}

For the \technique{change of measure}, we decrease the chance of a
one to \(q=p(1-\beta\sigma_m)\), choosing
\(a<\beta<1\). The relative decrease must exceed the allowed loss,
yet be small enough that the expected missed value stays \(o(m)\) under
the new product distribution \(Q\). For large \(m\), \(0<q<p\).
Under \(Q\) the log
likelihood ratio \(\Lambda=\ln(dQ/dP)\) satisfies
\begin{align*}
 \E_Q\Lambda
    &=m\left(q\ln\frac{q}{p}+(1-q)\ln\frac{1-q}{1-p}\right)
      =\left(\frac{\beta^2}{2}+o(1)\right)\ln m,\\
 \Var_Q\Lambda
    &=mq(1-q)\left(\ln\frac{q(1-p)}{p(1-q)}\right)^2=O(\ln m).
\end{align*}
These estimates follow by independence and \technique{Taylor expansion} at fixed
\(p\). We choose \(\beta^2/2<\gamma<1/2\). The likelihood ratio is at
most \(m^\gamma\) on \(\{\Lambda\le\gamma\ln m\}\), and \(A\le m\)
elsewhere. By~\eqref{bin:loss} and \technique{Chebyshev's inequality},
\begin{equation}\label{bin:miss}
    \frac{\E_Q A}{m}\le m^\gamma p\varepsilon_m
       +\Pr_Q(\Lambda>\gamma\ln m)
    =O\left(m^{\gamma-1/2}\sqrt{\ln m}+\frac{1}{\ln m}\right)=o(1).
\end{equation}

\textit{Imitation.}
We draw \(S\) from \(Q\) and turn each zero independently into a one
with probability \((p-q)/(1-q)\). The resulting type \(S'\) has law
\(P\) and can buy the option chosen by \(S\), so
\[
 u(S')\ge u(S)+(S'-S)\cdot x(S).
\]
Conditioning on \(S\) and using the utility bound under \(P\)
in~\eqref{bin:loss} gives
\begin{equation}\label{bin:extra}
    \frac{\E_Q\sum_i(1-S_i)x_i(S)}{m(1-q)}
    \le \frac{p\varepsilon_m}{p-q}
    =\frac{\varepsilon_m}{\beta\sigma_m}.
\end{equation}

\textit{Information in the chosen option.}
Let \(W\) be the option chosen by \(S\). We pick an independent uniform
index \(K\) from \(1,\ldots,m\). Given \(W,K\), we draw a delivery
bit \(D\) with probability \(x_K(S)\) of a one, using fresh randomness.
Write \(I\) for mutual information. Independence of the \(S_i\),
the \technique{subadditivity of conditional entropy} and the
\technique{data processing inequality} give
\[
 \ln |M|\ge I(S;W)\ge\sum_{i=1}^m I(S_i;W)
      =m I(S_K;W,K)\ge m I(S_K;D).
\]
The equality uses the fact that \(S_K\) is independent of \(K\).

Given \(S_K=1\), the chance of \(D=0\) is \(\E_Q A/(mq)=o(1)\)
by~\eqref{bin:miss}. Given \(S_K=0\), the chance of \(D=1\) is at most
\(a/\beta+o(1)\) by~\eqref{bin:extra}. Thus every limiting joint
law of \((S_K,D)\) has input probability \(p\) and the signal described
above with parameter at most \(a/\beta\). By continuity of mutual
information and monotonicity of \(J_p\), even for minimum-size menus
the lower limit in~\eqref{bin:rate} is at least \(J_p(a/\beta)\).
Letting \(\beta\uparrow1\) gives~\eqref{bin:rate}.

\textit{A single price.}
For \(a>1\) we choose \(1<b<a\) and price the bundle at
\(mp(1-b\sigma_m)\). The binomial \technique{Chernoff bound} with the same
relative entropy expansion at \(b\) in place of \(\beta\) bounds
the chance of no sale by \(m^{-b^2/2+o(1)}\). For large \(m\)
the relative loss is at most
\[
    b\sigma_m+m^{-b^2/2+o(1)}<a\sigma_m . \qedhere
\]
\end{proof}

\begin{proof}[Proof of~\eqref{eq:overhead}]
We choose the number of items so that the prescribed loss falls just
below the threshold in Lemma~\ref{lem:binary}. Fix \(p,a\in(0,1)\) and
\(0<c<2a^2(1-p)/p\). For \(m=\lfloor c\varepsilon^{-2}
\ln(1/\varepsilon)\rfloor\) we have
\(\varepsilon/\sigma_m\to\sqrt{cp/(2(1-p))}<a\).
Since the minimum size decreases weakly with the allowed loss,
\[
 C_\varepsilon\ge N(m,\varepsilon)-m
    \ge M_p(m,a\sigma_m)-m
    \ge \exp\bigl((J_p(a)-o(1))m\bigr).
\]
Subtracting \(m\) leaves the exponential rate unchanged since \(J_p(a)>0\).
Taking logarithms and then letting \(c\) increase to its upper endpoint gives
\[
 \liminf_{\varepsilon\downarrow0}
       \frac{\varepsilon^2\ln C_\varepsilon}{\ln(1/\varepsilon)}
 \ge 2a^2\frac{1-p}{p}J_p(a).
\]
The left side is independent of \(p\), so we may now let \(p\downarrow0\).
Differentiating at zero gives \(J_p(a)/p\to\ln(1/a)\). Taking
\(a=e^{-1/2}\) yields \(2a^2\ln(1/a)=1/e\).
\end{proof}

For fixed \(p\), the same proof gives the lower bound in
\[
 \ln\sup_m\bigl(M_p(m,\varepsilon)-m\bigr)
     =\Theta_p\bigl(\varepsilon^{-2}\ln(1/\varepsilon)\bigr).
\]
For the upper bound, above a sufficiently large multiple of
\(\varepsilon^{-2}\ln(1/\varepsilon)\) we have \(2\sigma_m\le\varepsilon\),
so the bundle suffices. Below it, separate sales use \(2^m\) options.

\begin{proof}[Proof of~\eqref{eq:vanishing}]
Suppose \(N(m,\varepsilon_m)=O(m)\). We fix \(p,a\in(0,1)\) and choose
\(\lambda>1/J_p(a)\) so that the binary lower bound on
\(n=\ceil{\lambda\ln m}\) items grows faster than \(m\). For large \(m\)
we add \(m-n\) items worth zero for sure. Deleting their coordinates from
each option preserves every utility and payment and can only shrink the
menu. Thus, whenever \(\varepsilon_m\le a\sigma_n\),
\[
   N(m,\varepsilon_m)\ge M_p(n,a\sigma_n)
      \ge m^{\lambda J_p(a)-o(1)}
\]
by~\eqref{bin:rate}. This rules out any infinite subsequence of such
\(m\). We take \(a=e^{-1/2}\) as in the proof of~\eqref{eq:overhead}.
Since \(n\sim\lambda\ln m\) and \(\ln n\sim\ln\ln m\), we can let
\(\lambda\downarrow1/J_p(a)\) and then \(p\downarrow0\) to obtain
\[
  \liminf_{m\to\infty}
       \varepsilon_m\sqrt{\frac{\ln m}{\ln\ln m}}
    \ge a\sqrt{\frac{1-p}{p}J_p(a)}
    \ \xrightarrow[p\downarrow0]{}\ \frac{1}{\sqrt{2e}} . \qedhere
\]
\end{proof}

\end{document}